\documentclass[journal]{IEEEtran}

\usepackage{amsmath,amsfonts,amssymb}
\usepackage{array}
\usepackage{textcomp}
\usepackage{stfloats}
\usepackage{url}
\usepackage{graphicx}
\usepackage{cite}
\usepackage{booktabs}
\usepackage{multirow}
\usepackage{listings}
\usepackage{xcolor}
\usepackage{newtxmath}
\DeclareMathSizes{8}{8}{6.2}{5.5}
\usepackage[no-math]{fontspec}
\usepackage[english]{babel}
\usepackage[hidelinks]{hyperref}

\usepackage{balance}
\begin{document}


\title{\bfseries Monolithic Graph Optimization and Co-Design\\for FPGA Vision Inference}
\hypersetup{
  pdftitle={Monolithic Graph Optimization and Co-Design for FPGA Vision Inference},
  pdfauthor={Uygar Ege Kocakir, H. Fatih Ugurdag}
}

\author{%
  \begin{tabular}{@{}c@{\hspace{32pt}}c@{}}
    Uygar Ege Kocakir & H. Fatih Ugurdag \\
    \footnotesize\texttt{uygar.kocakir@ozu.edu.tr} &
    \footnotesize\texttt{fatih.ugurdag@ozyegin.edu.tr} \\
    \multicolumn{2}{c}{\small Ozyegin University}
  \end{tabular}%
  \thanks{Uygar Ege Kocakir (Student~Member,~IEEE) and H. Fatih Ugurdag \mbox{(Senior Member, IEEE)}
  are with the Department of Electrical and Electronics Engineering, Özyeğin University,
  Istanbul 34794, Türkiye.}%
  \thanks{Data availability: the checkpoint, compiled model files, C++ inference engines,
  evaluation scripts, and identity manifests are available from the corresponding author upon
  reasonable request. The identities of the compiled model files are listed in
  Section~\ref{sec:setup}.}%
  \thanks{\textit{(Corresponding author: Uygar Ege Kocakir.)}}}

\IEEEaftertitletext{\vspace{-2\baselineskip}}
\maketitle

\begin{abstract}
\normalfont Fixed-instruction-set neural accelerators execute only the operators that their compilers support, and a loss of accuracy or speed after deployment can originate in the network graph, in its numerics, or in the host runtime. An end-to-end measurement combines these sources, so the loss is easily attributed to the wrong one. This paper describes a measurement-driven methodology that isolates the three sources in a
fixed order. It first replaces unsupported activations, such as SiLU, with hardware-compatible
alternatives and rewrites dynamic channel splits, such as the \textit{chunk} operation of the
\texttt{C2f} block, into function-preserving static branches. It then verifies that the
exported network computes the trained function before quantization error is assessed, and
finally evaluates host-side bottlenecks through staged runtime measurements. The use case is YOLOv8m on an FPGA-based deep-learning processing unit; generality is tested on YOLOv5su, from the same detector family, and on SSDLite320, from a different one. For YOLOv8m, these two graph changes collapse 149 compiler partitions into one accelerator
subgraph with no host fallback. An FP32 equivalence check then identified a defect in the
earlier graph export, before any quantization, so an accuracy collapse resembling a
quantization failure cannot be attributed to quantization alone. After correction, features computed on the accelerator and evaluated with the same FP32 detection
head reach $68.19\%$ mAP@0.5 on a fixed 500-image COCO \textit{val2017} subset, $0.72$ points
below the matched FP32 reference. In a separate on-board benchmark, the same compiled model
sustains $37.40$ frames per second in a video pipeline whose timing ends before output
readback, detection decoding, and non-maximum suppression. Across the three detectors, the same sequence leads to different, model-specific interventions.
\end{abstract}


\begin{figure*}[!t]
\centering
\includegraphics[width=\textwidth]{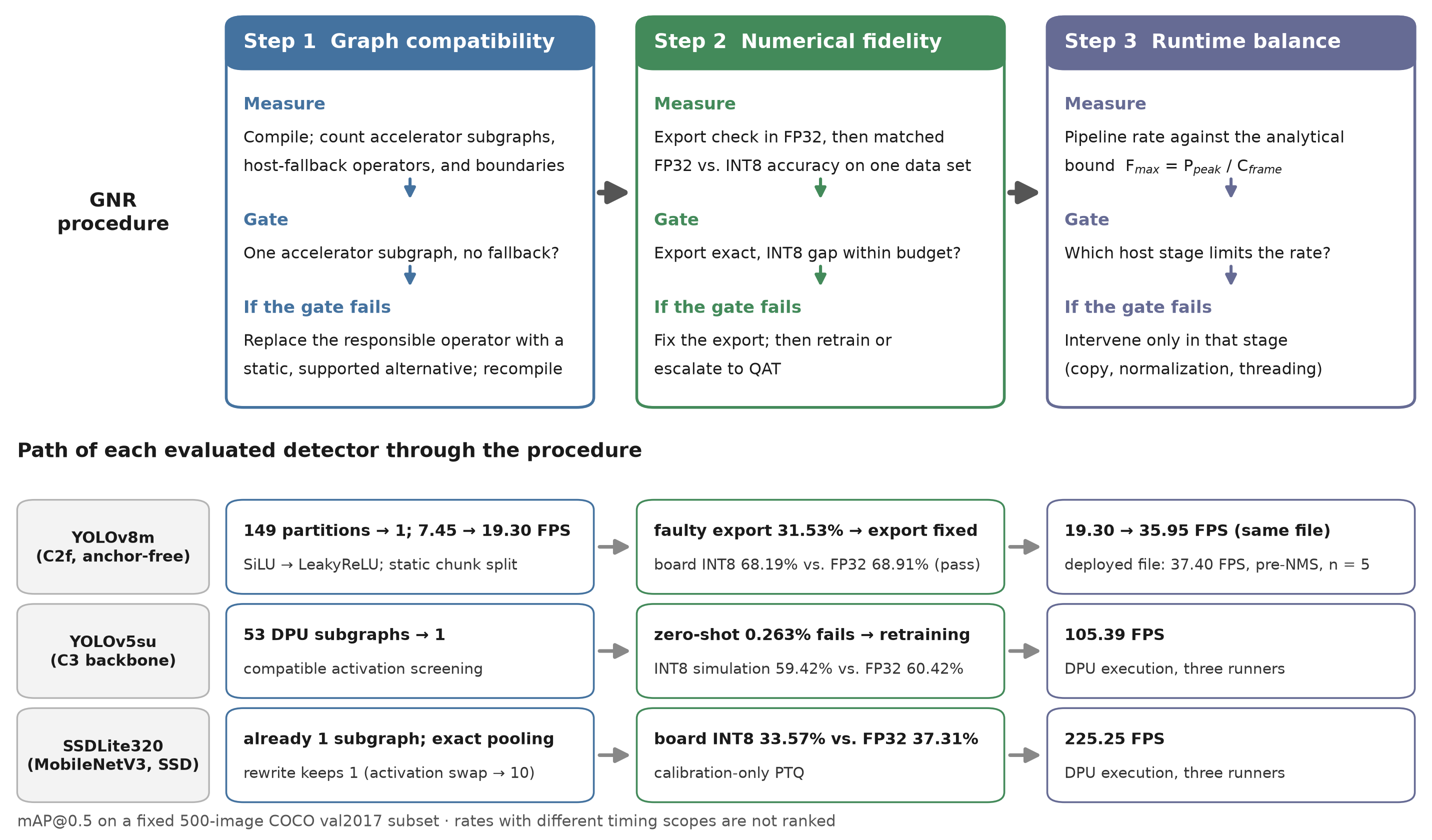}
\caption{The GNR procedure and the path of each evaluated detector through it. Top: each step
measures a quantity, applies a gate, and intervenes only when the gate fails; the next step
starts from the resulting model. Bottom: the outcome of each step for the three detectors. The
same sequence selects different interventions, namely operator substitution and an export
correction for YOLOv8m, retraining for YOLOv5su, and a mathematically exact pooling rewrite for SSDLite320.
For YOLOv8m, throughput and physical accuracy come from the same compiled model; the YOLOv5su
accuracy is an INT8 simulation result, and rates with different timing scopes are not ranked.}
\label{fig:overview}
\end{figure*}

\section{INTRODUCTION}
\label{sec:intro}
\IEEEPARstart{T}{he} migration of visual perception from centralized servers to the
network edge is driven by bounded worst-case latency, a fixed power envelope, and operation
without a guaranteed uplink, three constraints that cloud offloading cannot satisfy
simultaneously. Recent surveys of edge AI identify memory, compute, and energy requirements
as persistent limitations of embedded deployment
\cite{shuvo2022efficient,cordovacardenas2025edge}. On FPGAs, these limitations are reflected
in designs built around lightweight YOLO variants \cite{fang2025fpgabased}. Single-stage YOLO
detectors \cite{redmon2016yolo,li2022yolov,hussain2023yolov} dominate these designs; this work
uses the Ultralytics implementation of YOLOv8 \cite{jocher2023yolov8}.

Among candidate edge platforms, field-programmable gate array (FPGA)-based systems-on-chip can provide predictable
accelerator latency, which is valuable for closed-loop and safety-critical systems, and they
are widely regarded as attractive platforms for latency-sensitive edge-vision workloads
\cite{hozhabr2025survey,chowdhury2025nextgeneration}. A common way to use them without
per-network hardware design is a fixed-instruction-set accelerator overlay: a parameterized
compute array that is configured once at build time, receives instructions generated by a
vendor compiler, and executes only the operators that this compiler supports. Such overlays
trade peak efficiency for a repeatable deployment path, which explains their use as a
deployment target \cite{li2023edge,du2023accelerating} or as a comparison baseline
\cite{zhai2023fpgabased} in recent FPGA detection studies; the concept has also been extended
to adaptive compute platforms \cite{jia2023xvdpu}. We study this class of accelerators through
the deep-learning processing unit (DPU) of a Zynq UltraScale+ device, which couples a quad-core
ARM application processor \cite{arm_cortex_a53} with reconfigurable logic that hosts the DPU
\cite{xilinx_pg338,xilinx_ug1085}; the DPU is programmed through the Vitis AI toolchain
\cite{xilinx_ug1414}.

The common limitation of these overlays is that any operator outside the supported set splits
the network into accelerator and host partitions. This limitation shapes which networks are
deployed: FPGA detection studies predominantly target \emph{tiny} or \emph{nano} variants
\cite{zhang2022resourceconstrained,cali2025optimized,shen2025efficient,pan2024rapid}, a trend
that surveys of real-time FPGA detection and lightweight edge detectors also document
\cite{hozhabr2025survey,mittal2024comprehensive}. The obstacle to larger detectors is
not arithmetic alone: depth, branching, and operator coverage affect how much of the
network the compiler can keep on the accelerator. When such a detector is deployed, a loss of accuracy or speed can originate
in three places: unsupported operators can split the graph, the exported and quantized network
can deviate from the trained function, and the host processor can fail to feed the
accelerator. These sources are coupled. Removing graph fragments moves every layer into
integer arithmetic, and an accelerator that finally runs without interruption exposes the host
as the next limit. Because an end-to-end measurement combines all three sources, a loss is
easily attributed to the wrong one; an accuracy drop, for example, is readily ascribed to
quantization.

The cited deployment studies emphasize complementary parts of this problem. Layer-to-accelerator mapping and
host--accelerator data movement are central concerns in multi-DPU and automated FPGA
deployment frameworks \cite{du2023accelerating,pacini2023fpgai,haris2022secdatflite,nechi2023fpgabased},
and the limitations of calibration-based post-training quantization (PTQ) have been examined
\cite{fukuda2023evaluation,lee2022quantune}. Against this background, our focus is an
ordered procedure that checks the source of an observed loss before selecting an
intervention. This is a distinction in experimental organization, not a claim that no
prior work jointly considers graph, numerical, and runtime constraints.

This paper describes such a procedure. Given a network, a compiler, and a fixed accelerator,
it answers three questions in order. First, can the graph execute in a small number of
accelerator-resident subgraphs without host fallbacks? Second, once the graph is compatible,
does the exported network compute the trained function, and which part of the remaining
accuracy loss is caused by architectural substitution, low-precision arithmetic, preprocessing
geometry, or the physical implementation? Third, once accelerator execution is continuous,
which host stage limits the sustained input rate? We call this the Graph--Numerics--Runtime
(GNR) procedure; a final validation step attributes each measured gain to its intervention
through staged ablations. It uses only information that compiler-driven accelerators generally expose,
namely partition reports, tensor scaling factors, and host-side timing, and it is therefore not
tied to one vendor flow. Within convolutional vision detectors, it is model-agnostic at the
level of its diagnostics, metrics, and decision order; it does not imply that the same operator
substitutions or numerical parameters apply unchanged to every model. Fig.~\ref{fig:overview}
summarizes the procedure and the path that each evaluated detector takes through it. We
develop the procedure on YOLOv8m as the measured case study and test its generality on two
further detectors: YOLOv5su, which belongs to the same family but uses a different backbone,
and SSDLite320, which belongs to a different architectural family. Accuracy is measured
on the board for YOLOv8m and SSDLite320; for YOLOv5su, it is an INT8 simulation result.

Applied to YOLOv8m, the procedure traces the 149 compiler partitions of the unmodified network
to two operators, the SiLU activation and the dynamic \textit{chunk} split, and replaces them so
that the backbone and neck form one accelerator subgraph. It then shows that an accuracy
collapse that resembles a quantization failure originates in a faulty graph export; with a
faithful export, calibration-only INT8 execution on the board lies $0.72$ mean average precision (mAP) at an intersection-over-union (IoU) threshold of $0.5$, written mAP@0.5 points below
its FP32 reference. Finally, it identifies the host-side input path as the limit that remains
once the graph is monolithic; after a staged sequence of host-side changes, the deployed model sustains $37.40$~FPS in a video pipeline timed before non-maximum suppression (NMS). For the two additional detectors, the same sequence
prescribes different interventions.

\subsection*{Contributions}
This work makes the following contributions.

\begin{enumerate}
\item \textit{A reusable GNR diagnostic procedure for fixed-instruction-set accelerators.} The
procedure orders graph-compatibility analysis, staged numerical attribution with explicit
control levels, and host-runtime balancing, so that each intervention is selected by a
measured failure mechanism rather than by an optimization checklist (Section~\ref{sec:method}).

\item \textit{A measured graph-level intervention for a medium-scale detector.} An activation
substitution ($\mathrm{SiLU}\rightarrow\mathrm{LeakyReLU}$ with $\alpha=26/256$), which is not
function-preserving and is therefore evaluated against an accuracy control, together with a
function-preserving rewrite of the dynamic \textit{chunk} split into two static $1\times1$
convolutions, collapses the 149 partitions of the YOLOv8m backbone and neck into
\textbf{one} DPU subgraph with \textbf{zero CPU fallback} (Section~\ref{sec:surgery}). The
rewrite follows the function-preserving principle also reported for \texttt{C2f} blocks in
\cite{ji2026c2fdeploy}; the claim made here is the measured deployment outcome, not the
transformation itself.

\item \textit{A controlled decomposition of deployment accuracy with export verification.} The
exported graph is checked against the trained checkpoint before quantization. This check
identifies an export defect that invalidates a quantization-only explanation of an earlier
board collapse, and the
deployed model reaches $\mathbf{68.19\%}$ mAP@0.5 without quantization-aware training
(Section~\ref{sec:accuracy}).

\item \textit{A staged runtime evaluation under a common timing boundary.} The ablation shows
that graph consolidation exposes a host-side feeding limit and quantifies staged runtime
changes while distinguishing the final change of model file (Section~\ref{sec:throughput_results}).

\item \textit{A three-model execution of the GNR decision chain.} Applying the same questions to
YOLOv5su and SSDLite320 shows that the transferable element is the measure--gate--decide
sequence, not one fixed intervention (Section~\ref{sec:cross_model}).
\end{enumerate}

Section~\ref{sec:related} reviews related work, and Section~\ref{sec:background} specifies the
target platform and its analytical upper bound. Section~\ref{sec:method} formalizes GNR and
instantiates it for YOLOv8m. Section~\ref{sec:results} reports the ablations, the accuracy
validation, and the two additional models. Section~\ref{sec:discussion} discusses limitations,
and Section~\ref{sec:conclusion} concludes the paper.

\section{RELATED WORK}
\label{sec:related}

Prior work on FPGA detectors addresses accelerator design, compiler partitioning, quantization, and host-side data movement. We examine how each affects the interpretation of reported accuracy and throughput.

\subsection{FPGA Accelerators for Object Detection}
FPGA detector implementations differ in design methodology. Custom RTL and high-level
synthesis accelerators tailor the data path to a single network. They achieve high
utilization, but at the cost of engineering effort for each model. Examples include a
resource-constrained YOLOv2 mapping \cite{zhang2022resourceconstrained} and an optimized
YOLOv3-Tiny pipeline \cite{cali2025optimized}. Other examples are depthwise-separable and squeeze-and-excite
accelerators that reduce computation and resource demand through architecture-specific
optimization in low-level programmable logic \cite{shen2025efficient}. Similarly, convolution
engines reduce memory and off-chip traffic through hardware-friendly pruning
\cite{sui2023hardwarefriendly}. Automated frameworks such as FPG-AI
\cite{pacini2023fpgai} and SECDA-TFLite \cite{haris2022secdatflite} aim to reduce the design effort required to deploy trained networks on FPGAs. Comprehensive surveys
review FPGA-based neural-network accelerators and their optimization strategies
\cite{hozhabr2025survey,nechi2023fpgabased}. Across this literature, the deployed
detector almost always belongs to the tiny or nano class. In contrast, this work retains a
full \emph{medium}-scale backbone and adapts the \emph{network} to a fixed DPU rather
than adapting the data path to the network.

\subsection{Vendor DPUs and Graph Partitioning}
The \texttt{DPUCZDX8G} DPU \cite{xilinx_pg338} and Vitis AI compiler
\cite{xilinx_ug1414} trade peak compute efficiency for portability across
hardware targets. FPGA inference has been applied to remote sensing \cite{li2023edge,fang2025fpgabased}, vehicle
tracking \cite{zhai2023fpgabased}, PCB defect inspection \cite{pan2024rapid}, and multimodal
human-activity recognition \cite{ajili2022multimodal}, both through the vendor DPU flow
\cite{li2023edge,ajili2022multimodal} and through custom accelerators
\cite{zhai2023fpgabased,fang2025fpgabased,pan2024rapid}. In contrast, some approaches, such as
star trackers for space applications, use task-specific accelerators developed through
hardware--software co-design \cite{panousopoulos2024hwsw}. Recent architectures have
also moved AI acceleration directly into the Versal AI Engine fabric. XVDPU
\cite{jia2023xvdpu} and EQ-ViT \cite{dong2024eqvit} exemplify this direction; EQ-ViT
targets predictable low latency for transformer inference. Other work has documented the
compiler and scheduling bottlenecks that multi-DPU deployment introduces on heterogeneous FPGA systems
\cite{du2023accelerating}. Across these studies, the central observation is that operator
coverage is treated as an inviolable hardware constraint. Networks are usually limited to
those that the compiler can already map. For example, a recent study adapted model operators
to the DPU architecture by approximating attention to satisfy hardware constraints
\cite{karki2026attention}. The present work applies the same principle to activation and
tensor-slicing semantics and treats a single-partition graph as an explicit objective.
Closest to the graph-level component of this work, C2fDeploy \cite{ji2026c2fdeploy} removes the
runtime channel split of the YOLOv8 \texttt{C2f} block by partitioning the trained projection and
batch-normalization parameters offline, without retraining. On a Kria KV260 it consolidates nine
DPU subgraphs into one, verifies the rewrite by direct tensor comparison, and reports gains in
throughput, energy per execution, and accelerator utilization. The \texttt{C2f} treatment used
here rests on the same function-preserving principle, so we claim no priority for that
transformation; what this paper adds is the ordered diagnosis within which such a rewrite is
selected, verified, and separated from the accuracy effects of activation substitution.
\subsection{Quantization for Embedded Detection}
Affine integer quantization is widely used to accelerate inference on embedded devices;
it provides efficient execution based entirely on integer arithmetic
\cite{jacob2018quantization}. Several surveys classify and compare quantization methods
\cite{gholami2022survey,rokh2023comprehensive}. The rounding operator applied during the
forward pass has zero gradient almost everywhere. The straight-through estimator (STE)
\cite{bengio2013ste} and its variants \cite{zhou2016dorefanet} bypass this operator during
backpropagation, and they remain standard mechanisms for training low-bit-width networks.
Although PTQ can incur task-specific loss, calibration settings, output scales, model
identity, and preprocessing must be controlled before a loss can be assigned to it
\cite{lee2022quantune,fukuda2023evaluation}. quantization-aware training (QAT) is a distinct method in which
quantization is represented during optimization \cite{luo2026quantizationaware}; it
is not used in this work. Our matched evidence shows
that, once export equivalence is verified, calibration-only PTQ of the LeakyReLU YOLOv8m
file loses $0.72$ mAP@0.5 points on the physical DPU, whereas an unfaithful export loses
far more before any quantization question arises.

\subsection{Host-Side and Data-Movement Optimization}
Because vendor DPUs fix the compute pipeline in hardware, performance in these systems
depends primarily on how efficiently the accelerator is fed. Edge-platform benchmarks show
that achieved throughput can saturate far below nominal compute capacity, depending on
the system-level workload and software stack \cite{aljami2026benchmarking}. Likewise,
edge-AI surveys identify memory, computation, and energy requirements as fundamental
constraints on embedded deployment \cite{cordovacardenas2025edge,shuvo2022efficient}.
A recent deployment study of the same detector family on the same DPU architecture makes this
concrete: an INT8 YOLOv8m on a Kria KV260 reaches $0.87$~FPS end to end, and stage-level
profiling attributes $609.0$~ms per frame to host-side post-processing against $206.8$~ms of DPU
inference \cite{budak2026int8}. That measurement uses a different timing boundary from ours and
is therefore not comparable as a rate, but it independently identifies host-side processing as
the dominant term. Zero-copy DMA and table-driven input preparation are established techniques; what this work adds is a quantitative measurement of their effect. Section~\ref{sec:throughput_results} shows that host-side optimization alone moves the system beyond the real-time
threshold; it is therefore a first-order design criterion rather than a mere implementation detail.

\subsection{Positioning}
Prior DPU-based detector studies have generally selected network architectures that are
already compatible with the available operator set. Optimization studies, by contrast, commonly report graph conversion, quantization, or host acceleration as separate
activities. The individual intervention classes used here---operator substitution, FP32 adaptation followed by PTQ,
zero-copy buffers, lookup-table preprocessing, and multithreaded execution---are
established engineering techniques. We therefore do not claim that any one of them is new.
Nor do we claim that system-level evaluation distinguishes this work: \cite{ji2026c2fdeploy}
reports energy, memory-bandwidth, and accelerator-utilization measurements that the present
paper does not provide.
The scientific contribution is the GNR procedure. This procedure identifies when each
class is required, orders the interventions so that one bottleneck exposes the next, and
attributes the result through staged ablations with explicit control levels.

The YOLOv8m case study jointly modifies the detector graph, the numerical procedure, and
the host runtime to preserve a monolithic execution path for a medium-scale model.
Section~\ref{sec:sota} positions the resulting implementation relative to representative edge platforms. The distinguishing evidence is not throughput alone but
the joint measurement of four properties: a \emph{medium}-scale detector, real-time
throughput, a small deployment gap between physical INT8 execution and its matched
floating-point reference, and within-session throughput repeatability across five timing
windows. We do not measure the single-frame latency distribution or a worst-case bound, so we
make no claim about latency determinism. The surveyed literature reports the first three
properties under heterogeneous protocols that we did not remeasure. We state this combination
as a characteristic of the present system; we do not claim that earlier systems fail to
provide all four simultaneously.

\section{TARGET PLATFORM AND ANALYTICAL UPPER BOUND}
\label{sec:background}

On the ZCU102, the ARM processor prepares images and the DPU executes the compiled graph. The DPU configuration and the arithmetic workload give an upper bound against which we compare measured throughput.

\subsection{Xilinx ZCU102 Heterogeneous MPSoC}
The target is the AMD Xilinx ZCU102 Evaluation Kit (Rev.~1.1), which is built around the
Zynq UltraScale+ XCZU9EG-2FFVB1156E MPSoC \cite{xilinx_ug1085}. The platform is
partitioned as follows.

\begin{itemize}
\item \textbf{Processing system (PS):} A quad-core ARM Cortex-A53 at 1.2~GHz with
32-KB L1 instruction/data caches and a shared 1-MB L2 cache \cite{arm_cortex_a53}.
The PS connects to a 4-GB 64-bit DDR4 SODIMM at 2400~MT/s (19.2~GB/s peak bandwidth).
It runs PetaLinux 2022.2 and hosts video decoding and preprocessing. Detection decoding and NMS, which retains only the most confident of
overlapping boxes for the same object, lie outside the timed loop; Section~\ref{sec:results}
defines the throughput scope precisely.
\item \textbf{Programmable logic (PL):} Three \texttt{DPUCZDX8G} cores in the
\texttt{B4096} configuration (4096 peak operations per cycle per core) at 300~MHz
\cite{xilinx_pg338}, driven by Vitis AI Runtime (VART)~3.0 under Vitis AI~v3.5 \cite{xilinx_ug1414}.
\end{itemize}

\subsection{DPU Microarchitecture and Operator Constraints}
\label{sec:dpu_arch}
\begin{figure*}[!t]
\centering
\includegraphics[width=\textwidth]{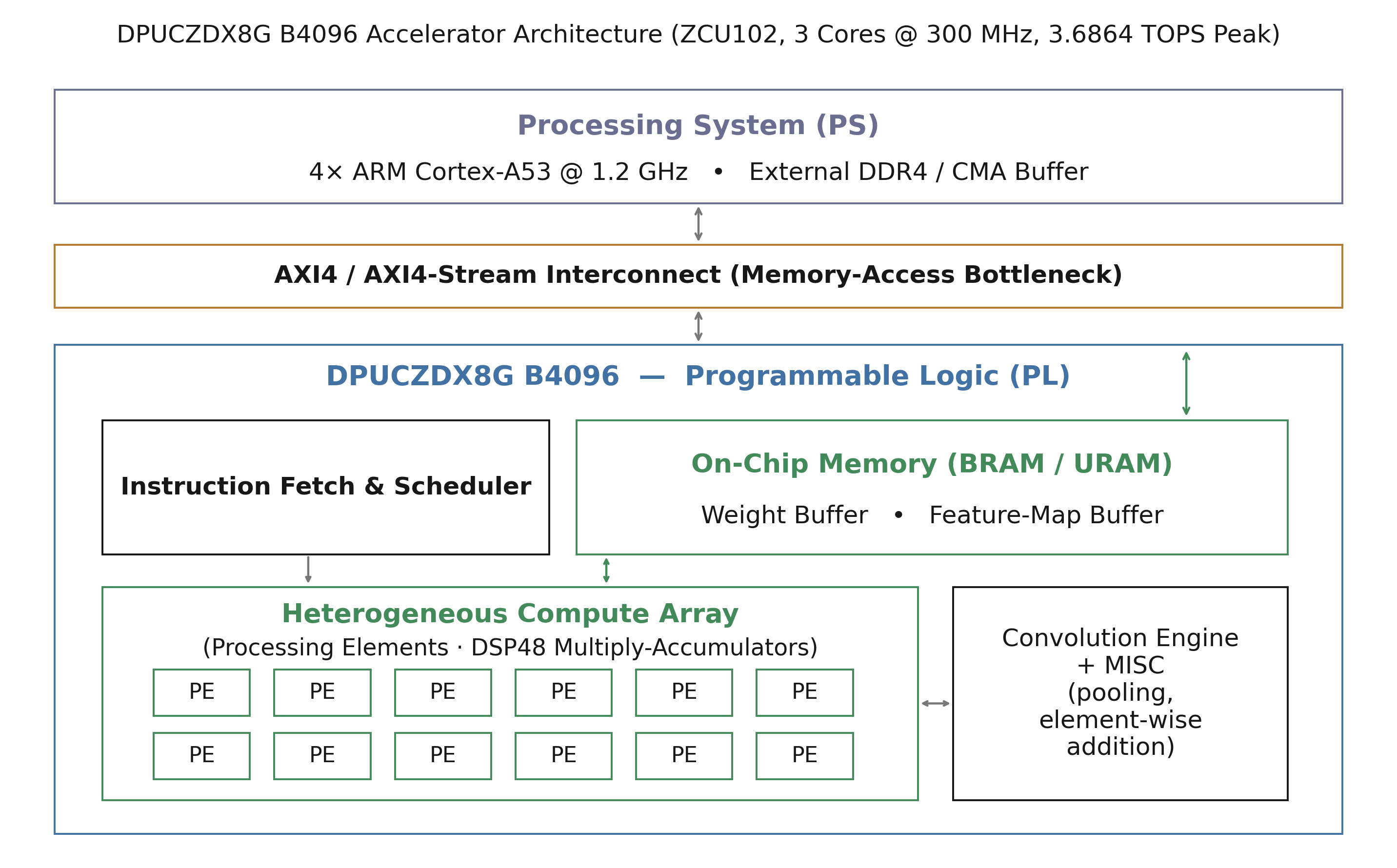}
\caption{The accelerator executes only hardware-mapped integer operators, so every unsupported operator returns execution to the PS. The PS sends
commands and weight/activation tensors through the AXI interconnect to the DPUCZDX8G \texttt{B4096} in the PL, where an instruction scheduler drives a compute
array of DSP48 multiply--accumulate units and on-chip BRAM/URAM buffers reuse weights and
feature maps. This constraint motivates Step~1 of the procedure (Section~\ref{sec:method}).}
\label{fig:dpu_arch}
\end{figure*}
Fig.~\ref{fig:dpu_arch} shows the microinstruction-driven DPUCZDX8G: an instruction scheduler feeds the DSP48 compute array, while on-chip buffers reuse weights and features \cite{xilinx_pg338}.

\begin{figure}[!t]
\centering
\includegraphics[width=\columnwidth]{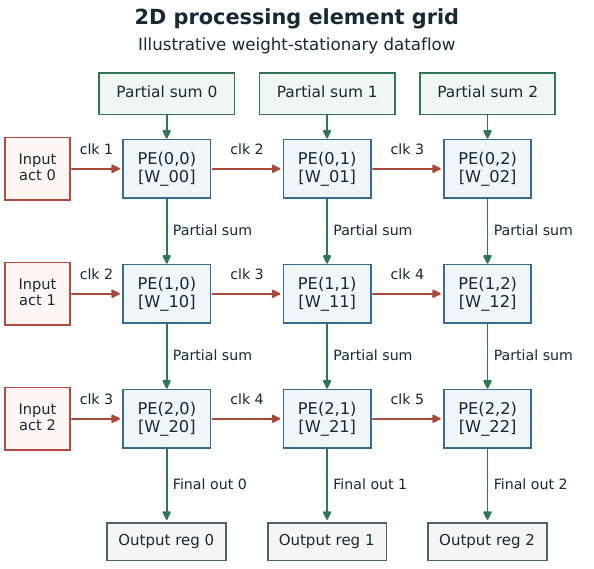}
\caption{Parallel convolution in the accelerator relies on reusing weights and activations across
a fixed grid of processing elements (PEs). The diagram is conceptual; it is not a
cycle-accurate representation of the unpublished DPUCZDX8G microarchitecture, and the panel
title names the textbook weight-stationary dataflow used for illustration rather than a
verified description of the vendor's routing. PG338 defines
the B4096 parallelism dimensions as PP${=}8$, ICP${=}16$, and OCP${=}16$
\cite{xilinx_pg338}.}
\label{fig:pe_array}
\end{figure}
Fig.~\ref{fig:pe_array} illustrates the vendor's parallelism dimensions, not an RTL implementation. PG338 documents on-chip reuse but not exact weight-stationary routing or cycle-level PE communication. Sustained throughput can therefore depend on Advanced eXtensible Interface (AXI) bandwidth and host feeding as well as arithmetic capacity \cite{jia2023xvdpu}; the latter is quantified in \eqref{eq:peak}.

\begin{figure*}[!t]
\centering
\includegraphics[width=\textwidth]{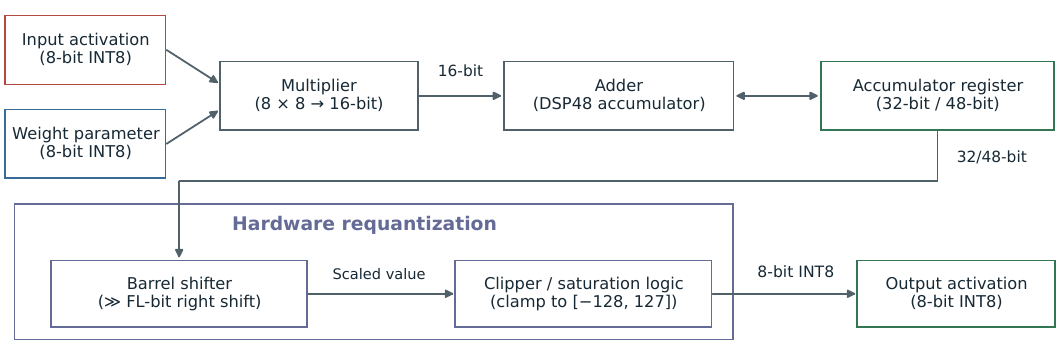}
\caption{Every INT8 layer ends by mapping a wide accumulator onto the power-of-two scale of the next
layer, so the tensor scales define the numerical behavior that Step~2 must verify. The
conceptual path consists of scaling or right shifting, rounding, and saturation; it does
not assert unpublished internal RTL blocks or a single-cycle DPUCZDX8G implementation.}
\label{fig:requant}
\end{figure*}
Fig.~\ref{fig:requant} maps a wide accumulator to INT8 through compiler-selected scaling or shifting, rounding, and saturation to $[-128,127]$. This conceptual chain explains the power-of-two scales verified in Section~\ref{sec:qat}.

Supported operations include convolution, depthwise convolution, pooling, elementwise addition, and ReLU-family activations. Unsupported SiLU and dynamic \textit{chunk} split the graph into DPU and host partitions, adding AXI round trips. The interventions in Section~\ref{sec:surgery} target these boundaries.

The three diagrams answer different questions: where instructions and tensors move, how parallel convolution reuses them, and how the accumulator returns to an INT8 representation. Together they connect the graph gate to supported operations and the numerical gate to tensor scales. They should not be read as a reconstruction of the vendor's unpublished internal routing or as evidence of cycle-level utilization.

\subsection{DPU Resource Footprint}
\label{sec:footprint}
The vendor-supplied ZCU102 image was not synthesized locally; resource estimates therefore use vendor characterization, not a design-specific place-and-route report. The low-RAM, low-DSP \texttt{B4096} configuration supports channel augmentation, depthwise convolution, average pooling, and LeakyReLU/ReLU6 \cite{xilinx_pg338_v34}. Per core it uses $53\,540$ LUTs, $105\,008$ registers, $257$ BRAM36Ks, and $562$ DSP48E2s. Tripling gives $160\,620$, $315\,024$, $771$, and $1\,686$, respectively: $58.6\%$, $57.5\%$, $84.5\%$, and $66.9\%$ of XCZU9EG budgets ($274\,080$, $548\,160$, $912$, and $2\,520$) \cite{xilinx_ds891}.

These are lower-bound estimates excluding interconnect, video/DDR infrastructure, and clocking. The high-DSP option instead needs $710$ slices per core, or $2\,130$ ($84.5\%$) for three \cite{xilinx_pg338}; the installed option was not queried. block RAM (BRAM) limits this configuration to three cores: four would require $1\,028$ blocks, exceeding $912$.

\subsection{Peak Compute and Frame-Rate Upper Bound}
In the \texttt{DPUCZDX8G} nomenclature, the number in \texttt{B4096} denotes the peak
number of \emph{operations} per cycle per core. Because each MAC consists of one
multiplication and one addition, this number is equivalent to $2048$ MACs per cycle
\cite{xilinx_pg338}. The aggregate peak of the three-core instance is therefore
\begin{equation}
P_{\mathrm{peak}} = 3 \times 4096\,\tfrac{\text{operations}}{\text{cycle}}
   \times 300\,\mathrm{MHz} = 3.6864\ \mathrm{TOPS}
\label{eq:peak}
\end{equation}
The portion compiled for the DPU is the YOLOv8m backbone and feature-pyramid neck
(layers 0--21; Section~\ref{sec:partition}). The deployed model file's DPU-subgraph
\texttt{workload} field reports $C_{\mathrm{frame}}=62.925$~GOP per $640\times640\times3$ inference (its architecture-adjusted \texttt{workload\_on\_arch} field is 65.105~GOP). The analytical normalization below uses the former, not a mixture of the two; the earlier throughput file used in the runtime ablation reports 63.274~GOP, which gives a 58.26~FPS reference. This count excludes
the detection head, which remains on the host. The bound thus applies to the
accelerated workload rather than to the entire detector.
The arithmetic throughput ceiling is
\begin{equation}
F_{\max} = \frac{P_{\mathrm{peak}}}{C_{\mathrm{frame}}} = \frac{3686.4\ \mathrm{GOP/s}}{62.925\ \mathrm{GOP/frame}} = 58.58\ \mathrm{FPS}
\label{eq:roofline}
\end{equation}
Both the peak rate and the compiler workload count one MAC as two operations. We use
Equation~\eqref{eq:roofline} as an ideal arithmetic reference for the measured pre-NMS
pipeline throughput. The resulting ratio is not a direct DPU-utilization measurement
or a complete-application efficiency because the numerator includes host-side work.

\subsection{DPU Memory Hierarchy}
\label{sec:memory}
Ping-pong buffering overlaps computation with transfers from DDR4 through AXI to on-chip BRAM/URAM. Host fallbacks interrupt this reuse and add DDR traffic, linking the memory hierarchy to the fragmentation bottleneck measured in Section~\ref{sec:results}.

\section{GENERAL DEPLOYMENT METHODOLOGY AND YOLOV8M CASE STUDY}
\label{sec:method}

We first describe how to choose an intervention from the compiler output, accuracy measurements, and runtime profile. We then apply these steps to YOLOv8m, from adapting the graph to feeding the three DPU cores.

\subsection{General Graph--Numerics--Runtime Procedure}
Fig.~\ref{fig:overview} defines the GNR gates above their model-specific decisions. For vision models on fixed- or restricted-instruction-set accelerators, the procedure orders four steps; Section~\ref{sec:gnr_traceability} maps them to evidence.

\begin{enumerate}
\item \textbf{Graph-compatibility audit.} Compile the stock model; record subgraphs, host fallbacks, boundaries, and transfers. Trace boundaries to unsupported operators, dynamic shapes, or control flow. Replace the responsible operations with static, supported alternatives and recompile. Where the replacement preserves the trained function, verify it numerically; where it does not, such as an activation substitution, evaluate it against an accuracy control. Minimize partitions within an explicit accuracy budget; one subgraph with no fallback is ideal, not mandatory (Section~\ref{sec:surgery}).

\item \textbf{Numerical-fidelity attribution.} Verify export fidelity before quantization. Let $A_{\mathrm{S}}^{\mathrm{FP32}}$ and $A_{\mathrm{L}}^{\mathrm{FP32}}$ denote stock and compatible checkpoints evaluated with identical geometry and tools; $A_{\mathrm{L}}^{\mathrm{INT8}}$ is physical execution of the compatible graph with matched weights, geometry, and evaluator. Let $A_{\mathrm{LB}}$ and $A_{\mathrm{AN}}$ denote one physical file's letterbox and anisotropic results:
\begin{align}
\Delta_{\mathrm{post}} &= A_{\mathrm{L}}^{\mathrm{FP32}}-A_{\mathrm{S}}^{\mathrm{FP32}}, \label{eq:general_accuracy}\\
\Delta_{\mathrm{deploy}} &= A_{\mathrm{L}}^{\mathrm{INT8}}-A_{\mathrm{L}}^{\mathrm{FP32}},\\
\Delta_{\mathrm{geom}} &= A_{\mathrm{AN}}-A_{\mathrm{LB}}. \label{eq:general_geometry}
\end{align}
The first contrast is observational unless training histories match. The second combines
quantization, compilation, and physical execution; it does not isolate them. The third changes
only geometry. For the decision rule we use the corresponding loss, defined so that a drop is
positive,
\begin{equation}
L_{\mathrm{deploy}} = A_{\mathrm{L}}^{\mathrm{FP32}} - A_{\mathrm{L}}^{\mathrm{INT8}}
= -\Delta_{\mathrm{deploy}},
\label{eq:loss_deploy}
\end{equation}
and escalate to QAT when $L_{\mathrm{deploy}} > \varepsilon_{\mathrm{acc}}$, where
$\varepsilon_{\mathrm{acc}}$ is the accuracy budget stated for the deployment
(Section~\ref{sec:qat}). The signed differences reported in the tables keep the
$\Delta$ convention and are not the loss used in this rule.

\item \textbf{Runtime balancing.} Define the timed scope and profile decoding, preprocessing, transfer, execution, and postprocessing. For a serial path $\mathcal{P}$ and a steady-state pipeline,
\begin{equation}
T_{\mathrm{serial}}=\sum_{i\in\mathcal{P}}T_i,
\qquad
F_{\mathrm{pipeline}}\leq\min_{i\in\mathcal{P}}\frac{m_i}{T_i}.
\label{eq:general_runtime}
\end{equation}
where $T_i$ is stage service time and $m_i$ is its parallel-worker count. These ideal capacity bounds are not sums of concurrent latencies; with one worker per stage, throughput is bounded by the inverse of the longest service time. Reprofile after graph consolidation: the bottleneck may move to preprocessing, copies, or scheduling. Select zero-copy buffers, integer lookups, producer--consumer decoupling, or core-matched workers accordingly (Section~\ref{sec:runtime}; ablation: Section~\ref{sec:throughput_results}).

\item \textbf{Causal validation.} Separate interventions into ablations and compare sustained throughput with the compiled workload's analytical ceiling. To isolate an accuracy effect, match weights, geometry, data, and metric; state remaining confounds (Section~\ref{sec:gnr_traceability}).
\end{enumerate}

The reusable contribution is the diagnostic order and its evidence requirements, not a universal operator substitution or quantization schedule. The following subsections instantiate it on YOLOv8m--ZCU102.

The order matters because resolving one failure can expose another: a fragmented network can be transfer-bound, whereas its consolidated version can become limited by input preparation. Likewise, a compiler-compatible graph can still compute a function different from its trained checkpoint. Graph success therefore does not bypass numerical checking, and numerical success does not establish throughput. Each gate supplies the starting point for the next measurement rather than a presumed performance gain.

\subsection{Vitis AI Deployment Flow}
\label{sec:vitis_flow}
\begin{figure*}[!t]
\centering
\includegraphics[width=\textwidth]{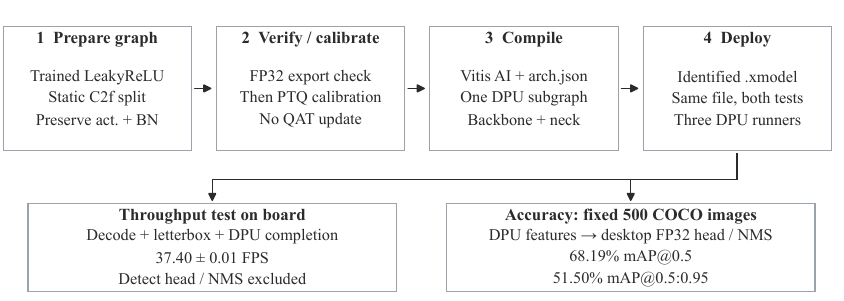}
\caption{One compiled model supports two explicitly separated measurements. Follow the upper
path through graph preparation, export verification and PTQ, compilation, and deployment.
The lower branches distinguish the timed pre-NMS board pipeline from accuracy evaluation
with a desktop FP32 Detect head and NMS. Neither branch substitutes for a full-pipeline
throughput measurement. Earlier files are retained only as labeled ablations.}
\label{fig:vitis_flow}
\end{figure*}
Fig.~\ref{fig:vitis_flow} follows one model through four stages, then separates throughput from accuracy evaluation \cite{xilinx_ug1414}:

\begin{enumerate}
\item \textbf{Model preparation.} In PyTorch, replace SiLU with LeakyReLU ($\alpha=26/256$) and dynamic C2f \textit{chunk} with static $1\times1$ convolutions. Exclude the Detect head's dynamic shapes and control flow; export P3/P4/P5 features, not boxes or scores (Section~\ref{sec:surgery}).
\item \textbf{Quantization.} Compare the exported FP32 graph with its checkpoint, then calibrate power-of-two scales using \texttt{torch\_quantizer('calib', ...)} on 200 letterboxed COCO \textit{val2017} images. Test mode exports INT8; no fake-quantization or STE training is used (Section~\ref{sec:qat}).
\item \textbf{Compilation.} \texttt{vai\_c\_xir} maps the quantized XIR graph to \texttt{B4096} instructions using \texttt{arch.json}, producing one DPU subgraph without CPU fallback.
\item \textbf{Deployment.} The same $24{,}010{,}040$-byte \texttt{.xmodel} runs with one worker per DPU core for both measurements. Accuracy evaluation applies the learned FP32 Detect head and NMS to dequantized outputs on the desktop. The timed C++ pipeline ends at DPU completion, excluding output readback and postprocessing; its input-path optimizations are detailed in Section~\ref{sec:runtime}.
\end{enumerate}

\subsection{Case-Study Network: YOLOv8m}
\label{sec:yolov8arch}
\begin{figure*}[!t]
\centering
\includegraphics[width=\textwidth]{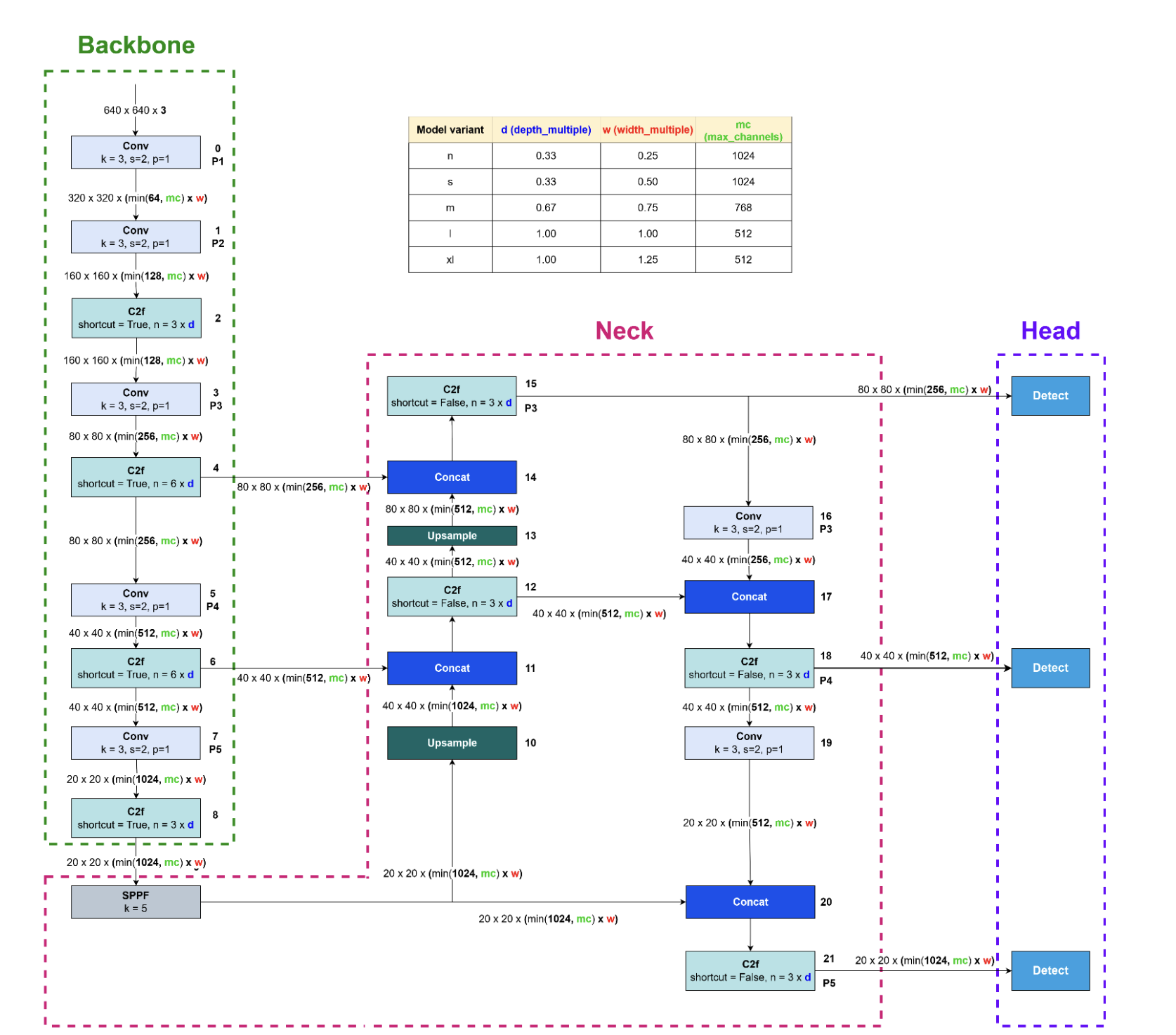}
\caption{YOLOv8m consists of a backbone, a neck, and a decoupled head; only layers $0$--$21$
(backbone and neck) are compiled for the accelerator in this work. The $d$ and $w$ values in
the block labels are the depth and width multipliers of the selected scale, and the
upper-right table lists them for all five scales. The \emph{medium} variant used here
corresponds to $d{=}0.67$, $w{=}0.75$, and $mc{=}768$. Adapted from Hidayatullah et
al.~\cite{hidayatullah2026yolo}.}
\label{fig:yolov8arch}
\end{figure*}

Fig.~\ref{fig:yolov8arch} separates YOLOv8m into backbone, neck, and head. YOLOv8 is an anchor-free, single-stage family whose five scales share a topology with different depth, width, and channel limits \cite{hidayatullah2026yolo}. The medium network has 25.9~M parameters; its scale settings are given in the figure.

Layers 0--8 combine strided convolutions and four C2f stages to form P3 ($80\times80$), P4 ($40\times40$), and P5 ($20\times20$). Layer 9's Spatial Pyramid Pooling--Fast (SPPF) uses successive $k=5$ max pools. The PANet/FPN-style neck (10--21) fuses scales through top-down and bottom-up \texttt{Upsample}/\texttt{Concat} paths. The layer-22 head attaches to layers 15, 18, and 21 for small, medium, and large objects; separate classification and box branches use Distribution Focal Loss (DFL) regression. Only layers 0--21 are compiled; the learned head remains on the host.

This cut preserves the multiscale features consumed by the original learned head. It is central to the evaluation design: the deployment comparison changes the backbone--neck execution while retaining the same head and postprocessing. The architecture figure should therefore be read together with the two measurement branches in Fig.~\ref{fig:vitis_flow}, rather than as a claim that every detector operation is accelerated.

\subsection{Architectural Intervention for Monolithic Partitioning}
\label{sec:surgery}
Fig.~\ref{fig:surgery} shows the two operator changes that Step~1 of the procedure selects for
YOLOv8m; this section derives them. It asks which operators cause the compiler to split the
network into 149 partitions, which accelerator-compatible alternatives can replace them
within a defined accuracy budget, and which of those replacements preserve the trained
function.

\subsubsection{Compatibility audit}
The stock graph splits at two unsupported operations: SiLU, $x\sigma(x)$, requires an exponential kernel absent from the INT8 instruction set; C2f divides channels through dynamic \texttt{torch.chunk}, whose output shapes the partitioner does not resolve statically. Compilation produces 149 partitions: 72 DPU and 77 CPU.

These boundaries require AXI transfers between DDR4 and on-chip buffers and interrupt buffer reuse (Section~\ref{sec:memory}); throughput falls to 7.45~FPS. The diagnosis thus targets partition-induced data movement, consistent with the mapping and transfer concerns of other FPGA deployment frameworks \cite{du2023accelerating,pacini2023fpgai,haris2022secdatflite,nechi2023fpgabased}.

\subsubsection{Workload partitioning}
\label{sec:partition}
The monolithic partition contains backbone--neck layers 0--21; its compiler-reported $62.925$~GOP defines \eqref{eq:roofline}. Layer 22, the decoupled Detect head, remains outside. At $640\times640$, its two $3\times3$ convolutions per branch per scale cost approximately $8.0$~GMAC ($16.1$~GOP), predominantly in the $80\times80$ classification branch.

A separate layer-wise analytical count gives $62.86$~GOP for backbone--neck and $16.08$~GOP for the head: $78.94$~GOP total, of which the head is $20.4\%$. These are architectural estimates, not measured profiles; the analytical and compiler counts are not added together. DFL reduction over $8400\times4\times16$ logits and NMS also remain host-side. Excluding the head enables the compiled monolithic partition, but its arithmetic ceiling and normalized throughput describe only the accelerated portion, not the complete detector.

This distinction is also necessary when interpreting the throughput tables: reaching a large fraction of the compiled workload's ceiling says nothing directly about the additional time needed to read features back and execute the excluded head. That application-level cost requires its own timing boundary.

\subsubsection{Binary-Fraction Fixed-Point Activation}
The original SiLU activation requires evaluating an exponential function, which has no INT8 equivalent
in the DPU instruction set. We replace it with
\begin{equation}
\mathrm{LeakyReLU}(x) =
\begin{cases}
x, & x \ge 0\\[2pt]
\alpha x, & x < 0
\end{cases}
\quad \alpha = \tfrac{26}{256} = 0.1015625
\label{eq:leaky}
\end{equation}
The slope is chosen so that it is representable as a binary fraction with denominator $2^8$,
which lets the negative branch be expressed as an integer multiplication by 26 followed by an
arithmetic right shift (\texttt{>> 8}) rather than as a general-precision multiply. The
representation of $\alpha$ itself is exact in this form; the INT8 result of the activation is
not, because the shift rounds and the output is saturated to the INT8 range, as in any other
layer of the compiled graph. We do not claim a specific internal implementation of the
operation in the accelerator, and the compiler does not expose one. Whether a slope outside
this family would cost an additional per-activation operation is a property of the vendor
toolchain that we did not measure.
The deployed checkpoint is retrained with this activation in FP32 for 48 epochs. Under the
same plain-letterbox evaluation script, it scores $2.54$ mAP@0.5 points below the stock
checkpoint. Because the training histories differ, this observed contrast is not a pure
activation effect (Section~\ref{sec:accuracy}). An earlier Hardswish variant of the network,
whose compiled graph adds hard-sigmoid and element-wise multiplication operations, ran at
only $21.71$~FPS on the board, so we deploy the LeakyReLU form.

\subsubsection{Reformulating C2f Tensor Slicing}
\begin{figure*}[!t]
\centering
\includegraphics[width=\textwidth]{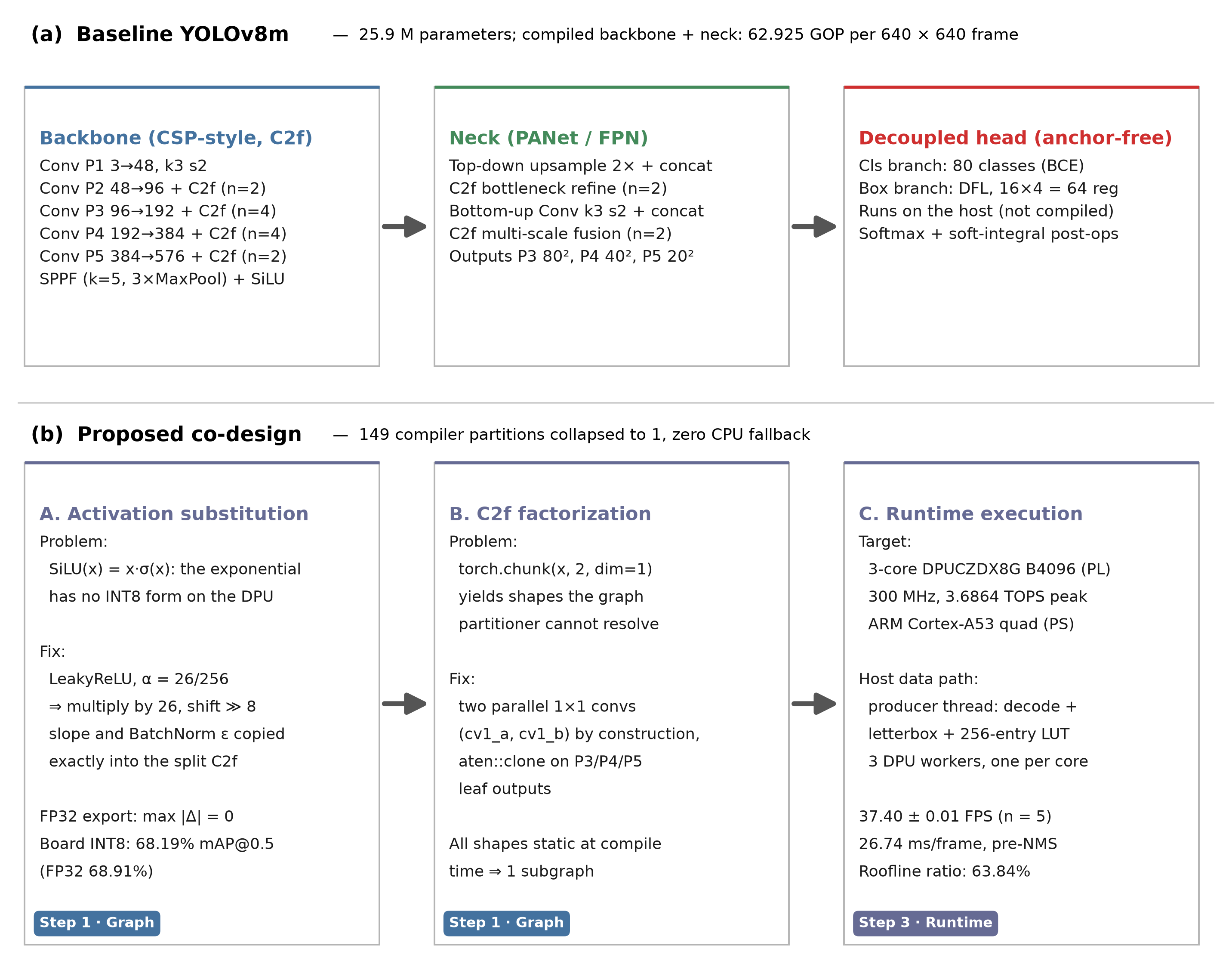}
\caption{Two operator changes make the full YOLOv8m backbone and neck executable as one accelerator
subgraph. (a) The reference network; its decoupled head runs on the host. (b) The proposed
co-design: SiLU is replaced by LeakyReLU ($\alpha=26/256$), an accuracy-affecting substitution,
and the dynamic \textit{chunk} split by two static $1\times1$ convolutions, a function-preserving
rewrite (Step~1), and a producer--consumer host runtime
feeds the three DPU cores (Step~3). The deployed file forms one DPU subgraph and provides
both the throughput and the physical accuracy measurements.}
\label{fig:surgery}
\end{figure*}

The standard C2f block executes \texttt{torch.chunk(x, 2, dim=1)}, and the partitioner
cannot resolve the output shapes of this operation statically. We instead factor the input
$1\times1$ convolution into two independent convolutions that produce the same channel
split by construction:
\begin{equation}
\mathrm{C2f}_{\mathrm{input}}(x) = \mathrm{Concat}\bigl(\mathrm{Conv}^{1\times1}_{a}(x),\ \mathrm{Conv}^{1\times1}_{b}(x)\bigr).
\label{eq:c2f}
\end{equation}
This reformulation is functionally equivalent to the original block, and the same
function-preserving principle for \texttt{C2f} blocks has been reported independently
\cite{ji2026c2fdeploy}. Splitting the output
channels of one $1\times1$ convolution after the fact is equivalent to distributing its weights across two $1\times1$ convolutions and concatenating their
outputs. The two branches contain the same parameters as the split convolution. The only
difference is that every tensor shape is now known at compile time. The split must also
copy the activation and BatchNorm parameters of the original convolution: both branches keep
$\alpha=26/256$ and the trained BatchNorm $\varepsilon=10^{-3}$ and momentum $0.03$. With this
export, the P3/P4/P5 outputs equal those of the unsplit network with a maximum absolute
difference of $0$ in FP32. An export that instantiates the branches as default convolution
blocks instead inserts 16 Hardswish activations and a BatchNorm $\varepsilon$ that differs
from the trained value; Section~\ref{sec:accuracy} quantifies its effect. We also add explicit
leaf-node cloning (\texttt{aten::clone}) at the three detection-scale outputs. Together,
these changes let the compiler resolve P3 ($80\times80\times192$), P4 ($40\times40\times384$),
and P5 ($20\times20\times576$) as terminal tensors of a single partition.
Fig.~\ref{fig:surgery} summarizes both transformations.

\subsection{Export Verification, PTQ Calibration, and Preprocessing Geometry}
The second gate in Fig.~\ref{fig:overview} and the second block of
Fig.~\ref{fig:vitis_flow} require an export check before calibration. The following
subsections explain the weight provenance, tensor scales, and preprocessing geometry
behind that gate; Section~\ref{sec:accuracy} provides the corresponding evidence.
\label{sec:qat}

Post-training quantization (PTQ) converts a trained network to integer precision through calibration alone,
and the Vitis AI flow supports it directly \cite{xilinx_ug1414}. The limitations of this
calibration-based route are examined in \cite{fukuda2023evaluation,lee2022quantune}.
A monolithic graph, however, requires operator rewrites, and a loss can be attributed to
integer arithmetic only after the rewritten graph is shown to compute the trained function.
In this case study, an export that split the C2f input convolution without preserving its
activation and BatchNorm parameters introduced 16 Hardswish activations and reached only
$31.53\%$ mAP@0.5 on the board. A faithful export of the same checkpoint, verified to be
exact in FP32, reaches $68.19\%$ on the same board with calibration-only PTQ.

\subsubsection{Quantization and Calibration}
For a power-of-two scale $s=2^{-k}$, signed 8-bit quantization maps
\begin{equation}
q = \mathrm{clamp}\!\left(\left\lfloor \frac{W}{s} + 0.5 \right\rfloor, -128, 127\right),
\qquad \hat{W} = q\,s .
\label{eq:quant}
\end{equation}
The Vitis AI quantizer selects $k$ for every tensor by calibration alone. For the deployed
file, \texttt{torch\_quantizer('calib', ...)} runs 200 COCO \textit{val2017} images with
letterbox preprocessing through the exported FP32 graph, and test mode exports the INT8
graph without any further weight update. No fake-quantization nodes or straight-through
gradients \cite{bengio2013ste} are used. The 200 calibration images are the first 200 of the
sorted \textit{val2017} list; calibration reads only activation statistics and uses no
annotations. These images overlap the fixed 500-image evaluation subset; the reported
accuracy is therefore a calibration-overlapping subset result, not a held-out estimate.
Within GNR, QAT is the escalation
reserved for a calibration result that violates a stated accuracy budget. No numerical budget
was registered in advance for this case study, so we do not present the outcome as a
predefined gate that was passed: we report the measured $0.72$-point board gap and the
decision taken, which was to deploy the calibration-only file without escalating to QAT.

\subsubsection{Training and Export Provenance}
The deployed checkpoint is the LeakyReLU network retrained in FP32 for 48 epochs from the
pretrained stock weights (batch 64, initial learning rate $10^{-3}$). The compound YOLOv8 objective
$\mathcal{L}=\lambda_{\mathrm{box}}\mathcal{L}_{\mathrm{CIoU}}
+\lambda_{\mathrm{cls}}\mathcal{L}_{\mathrm{BCE}}
+\lambda_{\mathrm{dfl}}\mathcal{L}_{\mathrm{DFL}}$
uses the framework's default loss weights. The export wrapper reconstructs the
backbone--neck with the static C2f split and copies every activation and BatchNorm
parameter. Before calibration, the exported graph reproduces the checkpoint's P3/P4/P5
outputs exactly and its $68.91\%$ mAP@0.5 and $51.88\%$ mAP@0.5:0.95 under the
plain-letterbox evaluator.

Two earlier files are retained only as ablations. The first is a throughput file exported
from a different LeakyReLU checkpoint. It supports the runtime ablation in
Section~\ref{sec:throughput_results}; because no matching trained detection head is available
for it, its accuracy is not reported. The second is a Hardswish file exported from a
separately fine-tuned checkpoint; it supports the preprocessing-geometry comparison.
Table~\ref{tab:training_config} summarizes the documented stages.

\begin{table}[!t]
\centering
\caption{DOCUMENTED TRAINING AND QUANTIZATION STAGES. \\NO STAGE USES QUANTIZATION-AWARE TRAINING.}
\label{tab:training_config}
{\footnotesize\setlength{\tabcolsep}{2.5pt}
\begin{tabular}{@{}>{\raggedright\arraybackslash}p{0.28\columnwidth}>{\raggedright\arraybackslash}p{0.14\columnwidth}cccc@{}}
\toprule
\textbf{Stage} & \textbf{Hardware} & \textbf{\shortstack{Number\\format}} & \textbf{Epochs} & \textbf{Batch} & \textbf{\shortstack{Initial\\learning rate}} \\
\midrule
LeakyReLU retraining (deployed checkpoint) & RTX A6000 & FP32 & $48$ & $64$ & $10^{-3}$ \\
\\PTQ calibration of the deployed file & Desktop CPU & INT8 & $0$ & --- & --- \\
\\Fine-tuning for the Hardswish ablation file & Not recorded & FP32 & $10$ & $32$ & $10^{-4}$ \\
\bottomrule
\end{tabular}}
\end{table}
The three DPU output tensors carry independent power-of-two scales. The compiler assigns
fractional-bit positions $k=5$, $4$, and $4$ to the $80\times80\times192$,
$40\times40\times384$, and $20\times20\times576$ tensors, respectively. Host-side
dequantization therefore applies $s=2^{-5}$, $2^{-4}$, and $2^{-4}$, corresponding to
divisors $32$, $16$, and $16$. Section~\ref{sec:results} validates these exponents with
two independent methods and quantifies the accuracy penalty of an incorrect choice.

\subsubsection{Letterbox Geometry and Analytically Invertible Coordinate Mapping}
Two principal approaches convert an input image to the $640\times640$ square that the
network expects, and the choice between them directly affects accuracy. \emph{Anisotropic} resizing maps
the image directly to the target resolution without preserving its original aspect ratio.
The different horizontal and vertical scale factors distort object shapes; for
example, vehicles in a wide scene appear horizontally compressed. The \emph{letterbox}
(isotropic) approach instead applies a single aspect-ratio-preserving scale factor and
pads the remaining area with neutral gray, so object geometry is preserved. Standard direct bilinear resizing is anisotropic and therefore distorts geometry, so we use letterboxing for the accuracy-oriented configuration. For source dimensions
$H\times W$,
\begin{equation}
r = \min\!\left(\tfrac{640}{H}, \tfrac{640}{W}\right),\ \
dw = \tfrac{640 - Wr}{2},\ \
dh = \tfrac{640 - Hr}{2},
\label{eq:letterbox}
\end{equation}
with symmetric padding in neutral gray $(114,114,114)$. Network box coordinates are
mapped back to the original image through the exact inverse
\begin{equation}
x_{\mathrm{src}} = \frac{x_{\mathrm{box}} - dw}{r},
\qquad
y_{\mathrm{src}} = \frac{y_{\mathrm{box}} - dh}{r}
\label{eq:inverse}
\end{equation}
Equations~\eqref{eq:letterbox} and \eqref{eq:inverse} define an analytically invertible,
aspect-ratio-preserving coordinate map. The image transformation itself, however, is not
lossless, because resampling, integer padding, rounding, and boundary clipping still apply.
The principal benefit of letterboxing is that it restores the consistency between training
and inference that anisotropic scaling disrupts. Because the network sees letterboxed
images during training, anisotropic resizing at deployment changes object proportions in
a way the network has never learned. The resulting accuracy loss arises directly from
this mismatch rather than from numerical quantization. Additional training
does not directly remedy the geometric distortion unless the preprocessing
mismatch is resolved first.
Section~\ref{sec:accuracy} reports the matched within-file effect of this geometry change, measured on the earlier
Hardswish file, and explains why a second contrast in that file is not a pure geometry effect.

For the deployed file, throughput and physical accuracy are measured with the same binary
and the same letterbox geometry. The geometry comparison above uses the earlier Hardswish
file, for which both geometries were evaluated on the board; the deployed file was evaluated
only with letterbox. The runtime ablation in Section~\ref{sec:results} times an anisotropic
path, which uses a single \texttt{cv::resize} call, and the letterbox path of
\eqref{eq:letterbox} with the earlier throughput file (MD5
\texttt{729baff42db7ab6897123b589cd59b34}) in the same board session, over the same
1000-frame pre-NMS boundary, and in five timing windows each.
\subsection{Embedded C++ Inference Runtime}
\label{sec:runtime}
\begin{figure*}[!t]
\centering
\includegraphics[width=0.80\textwidth]{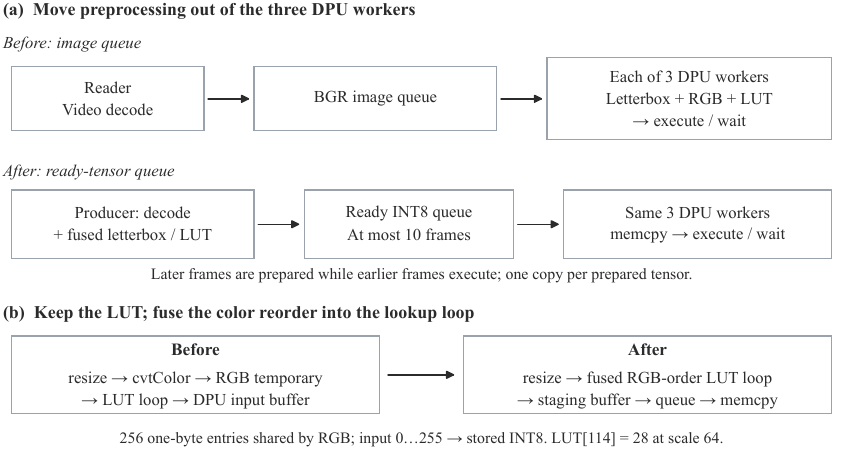}
\caption{The final runtime overlaps input preparation with accelerator execution without
adding a DPU worker. (a) Previously, each of three workers prepared its own image before
dispatch; the final producer prepares INT8 tensors ahead of those same workers.
(b) The existing 256-entry LUT is retained, but BGR-to-RGB channel selection and LUT
conversion share one pixel loop, eliminating the separate RGB temporary. The final
path still copies each prepared tensor into its runner's input buffer. Arrows show
dependencies, not measured durations; the individual fused operations were not timed as
isolated ablations.}
\label{fig:runtime_mechanism}
\end{figure*}

Fig.~\ref{fig:runtime_mechanism} is the reading guide for the host implementation.
Panel (a) contrasts an image queue with a ready-tensor queue; panel (b) shows how the
color reorder is fused with lookup table (LUT) conversion. These are changes in data movement and
scheduling, not additional DPU cores. The subsections below explain the buffer access,
lookup operation, and concurrency shown in the figure; Section~\ref{sec:throughput_results}
reports the measured stages separately.

Even with a perfectly monolithic graph, the ARM host processor (PS) must feed the
accelerator. The input path has two steps: per-pixel floating-point normalization
($x/255.0$) over $640\times640\times3$ elements, followed by a \texttt{memcpy} from user
space into contiguous memory allocator (CMA). CMA is the physically contiguous, driver-allocated memory region that the
DPU can read directly. These two operations consume so much of the Cortex-A53 budget
that the monolithic system still reaches only $19.30$~FPS, or $33.1\%$ of its
analytical upper bound (Section~\ref{sec:results}). Optimizing only the inference graph
would therefore leave most of the attainable performance unrealized.

\subsubsection{Zero-Copy Acquisition of the CMA Pointer}
The earlier in-place path obtains the runner's DPU-visible input-buffer pointer and writes preprocessing results there directly:
\begin{lstlisting}
auto inputs = runner_ext->get_inputs();
uint64_t addr; size_t sz;
std::tie(addr, sz) =
    inputs[0]->data(std::vector<int>{0,0,0,0});
int8_t* dpu_ptr = (int8_t*)addr;
\end{lstlisting}
This avoids an intermediate output buffer and copy. Cache coherence is delegated to VART: the input path performs no explicit maintenance and relies on runtime synchronization when \texttt{execute\_async} is called. Driver synchronization was not instrumented; its location and individual cost are not claimed, although that cost is included in timing.

\subsubsection{Division-Free $O(1)$ Normalization}
Normalization and input quantization are computed once into a software LUT:
\begin{equation}
\mathrm{LUT}[i] = \mathrm{int8}\!\left(\left\lfloor\frac{i}{255}\cdot s_{\text{input}}\right\rfloor\right),
\qquad i \in [0,255].
\label{eq:lut}
\end{equation}
Its 256 signed one-byte entries total 256 bytes and are shared by RGB channels. An unsigned channel value, not a pixel position, indexes the table. With $s_{\mathrm{input}}=64$, indices $0$, $114$, and $255$ hold $0$, $28$, and $64$. Each conversion becomes a byte lookup; resize and coordinate arithmetic remain. This ARM software table is not a PL LUT resource. It predates the final runtime, which fuses it with channel reordering (Fig.~\ref{fig:runtime_mechanism}(b)).

\subsubsection{Loop-Unrolled Input Preparation and Core-Matched Threads}
The earlier input loop writes 16 scalar lookups per iteration directly into CMA:
\begin{lstlisting}
for (; p <= total - 16; p += 16)
    for (int k = 0; k < 16; ++k)
        dpu_ptr[p + k] = precalc_lut[frame_ptr[p + k]];
\end{lstlisting}
Unrolling reduces loop and branch overhead, not arithmetic precision. An unused 128-bit \texttt{vld1q\_u8} load is eliminated by the compiler, so the measured gain is not attributed to single-instruction multiple-data (SIMD). One NEON \texttt{vqtbl} addresses at most 64 table bytes; a 256-entry lookup requires multiple operations and range selection \cite{arm_neon}. Vectorized multiply--shift conversion is a possible alternative, not implemented here. Three workers drive the three DPU cores through a locked frame queue, allowing preparation and inference of different frames to overlap.

\subsubsection{Decoupled Producer--Consumer Pipeline}
In Fig.~\ref{fig:runtime_mechanism}(a), a separate producer decodes and letterboxes frames. Its fused loop writes R/G/B by indexing the LUT with source BGR channels 2/1/0, removing \texttt{cvtColor} and the RGB temporary. It reuses a \texttt{thread\_local} resized image but still allocates a staging vector per frame and fills the entire target with the LUT value for gray 114 before writing the image region.

A locked queue holds up to 10 prepared tensors. Each of three DPU workers copies a $640\times640\times3$ INT8 tensor ($1.23$~MB) into its runner's CMA buffer, then calls \texttt{execute\_async}/\texttt{wait}. This trades the earlier zero-copy write for one copy per frame, moving preparation off dispatch workers and overlapping it with execution. It reduces starvation opportunities, not all waiting; it does not prove full utilization. Timing boundaries remain unchanged.

The change in queue contents is the key scheduling distinction: workers previously received images and had to prepare them before dispatch, whereas they now receive ready INT8 inputs. This is not an additional DPU worker or an increase in accelerator arithmetic capacity. The producer and three runners overlap different frames; consequently, total elapsed time divided by frame count describes throughput spacing, not the latency experienced by an individual frame.

\section{EXPERIMENTAL RESULTS}
\label{sec:results}

The experiments below validate the GNR procedure on the YOLOv8m--ZCU102 case study and on
two additional models. The throughput sequence tests whether removing each bottleneck
exposes the next one. The accuracy sequence implements the contrasts in
\eqref{eq:general_accuracy}--\eqref{eq:general_geometry} with explicit control levels.
Analytical bounds and projections are labeled as such; all other values are measured, and
desktop results are distinguished from physical-DPU results. For YOLOv8m, the deployed
LeakyReLU file is measured for both throughput and physical accuracy; earlier files appear
only in labeled ablations. The generality claim concerns the diagnostic procedure; it does
not guarantee that another model will attain the same speed or accuracy.

\subsection{Experimental Setup}
\label{sec:setup}
\begin{figure*}[!t]
\centering
\includegraphics[width=0.85\textwidth]{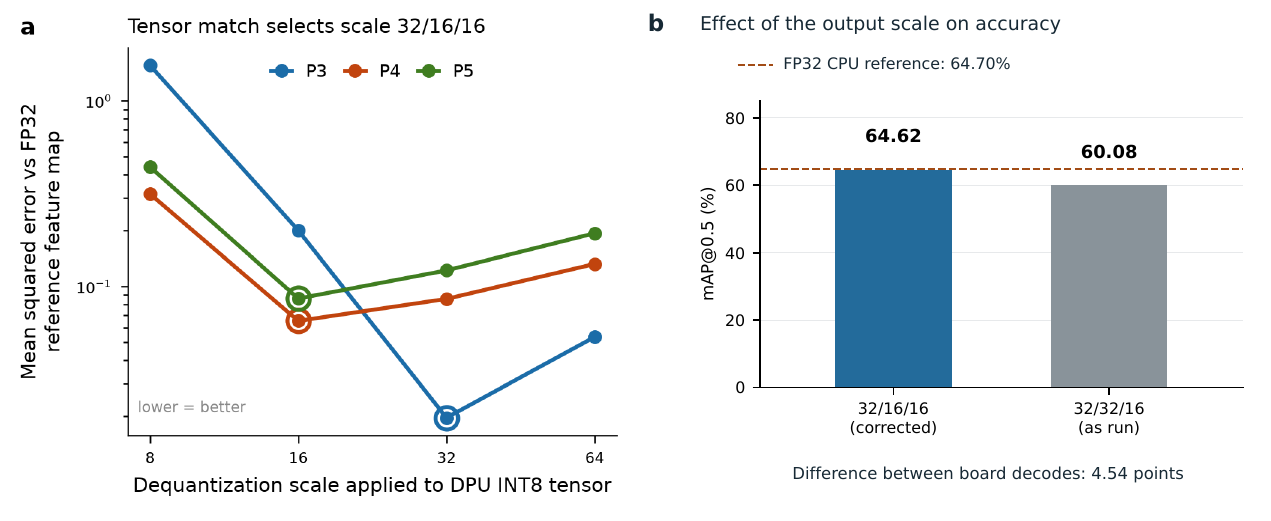}
\caption{The three INT8 output tensors must be decoded with the compiler-assigned scales: a single
factor-of-two error on one head costs $4.54$ mAP@0.5 points. (a) The mean-squared error
between rescaled hardware tensors and floating-point reference feature maps, scanned over
candidate divisors, is minimal at $32$, $16$, and $16$ for $P_3$, $P_4$, and $P_5$; this
matches the compiler assignment stored in the \texttt{xmodel}, and the two independent
methods agree. (b) For the earlier Hardswish file on the 500-image subset, correct decoding
gives $64.62\%$ mAP@0.5 against a $64.70\%$ desktop floating-point reference, whereas a
factor-of-two scale error on $P_4$ reduces the same hardware outputs to $60.08\%$. The
deployed LeakyReLU file uses the same divisors.}
\label{fig:dequant}
\end{figure*}

\begin{itemize}
\item \textbf{Model-file identity:} The YOLOv8m throughput and physical-accuracy results are
both measured with the same compiled file, \texttt{yolov8m\_\allowbreak clean\_\allowbreak
leaky\_\allowbreak zcu102.xmodel} ($24\,010\,040$~bytes, MD5
\texttt{73316802009ab61bcf92bc216be91af5}), whose graph contains LeakyReLU and no Hardswish
operator. An earlier throughput file (MD5 \texttt{729baff42db7ab6897123b589cd59b34}) and an
earlier Hardswish file (MD5 \texttt{62fb72a0ee9aa44b773fb34b357f3083}) are retained only for
the labeled ablations.
\item \textbf{Hardware and training:} ZCU102 (XCZU9EG), three \texttt{B4096} cores at 300~MHz; PetaLinux 2022.2, VART 3.0, Vitis AI 3.5, OpenCV 4.5.2. Training uses an RTX A6000 (48~GB), PyTorch 1.13.1, and TorchVision 0.14.1.
\item \textbf{Throughput:} Each board run processes 1000 frames. Stages 2--7 time video decoding, preprocessing, and the compiled backbone--neck DPU pass, ending when the consumer receives completion. Output readback, detection decoding, and NMS are excluded. Stage 1 instead times bare \texttt{cv::dnn forward()} on a synthetic $640\times640$ input; it supplies CPU latency context, not a scope-matched speedup baseline.

The source \texttt{test\_video.avi} (MD5 \texttt{79d871d0b74bcc0ace92d2a39ac86167}) contains 377 frames at $768\times432$ and 12.5~fps. Looping it approximately $2.65$ times supplies 1000 inputs, each resized to $640\times640\times3$, without reducing per-frame work. These are not 1000 distinct scenes (Section~\ref{sec:discussion}).
\item \textbf{Accuracy:} All YOLOv8m comparisons use the fixed 500-image COCO \textit{val2017} subset \cite{lin2014coco} and official \texttt{pycocotools}. mAP@0.5 uses IoU $0.5$; mAP@0.5:0.95 averages thresholds from $0.50$ to $0.95$ and tests tighter localization. Sampling limitations are stated in Section~\ref{sec:discussion}.

For physical INT8 evaluation, \texttt{vart::Runner} executes layers 0--21 on the ZCU102. Its channel-last INT8 outputs ($80\times80\times192$, $40\times40\times384$, $20\times20\times576$) are transferred unchanged and dequantized using compiler-assigned \texttt{fix\_point} exponents read from the board graph (Section~\ref{sec:qat}). The layer-22 FP32 Detect head, decoding, NMS, and inverse letterbox transform execute on the desktop. The reference shares this head and postprocessing. Their difference therefore covers quantization, compiler mapping, and physical execution of the backbone--neck, not an all-INT8 detector; these effects are not individually isolated.

Fig.~\ref{fig:dequant} verifies output scales through both compiler attributes and minimum feature-map mean-squared error against FP32. The methods agree. On the earlier Hardswish file, using divisor $32$ instead of $16$ for P4 loses $4.54$ mAP@0.5 points; the deployed file uses the same correct divisors. The earlier file's geometry comparison holds the subset and tools fixed, changing only preprocessing.
\end{itemize}

The two protocols answer separate questions. The throughput run measures how quickly the host and accelerator sustain the defined input path; the accuracy run retains outputs and evaluates detections from physical feature tensors. Using the same compiled file links their model identity, but does not make desktop postprocessing part of the timed board pipeline. Accordingly, the numerical comparison is a matched deployment contrast, and the rate remains explicitly pre-NMS.

\subsection{Three-Model Results and Measurement Scopes}
\label{sec:three_model_results}
\begin{figure*}[!t]
\centering
\includegraphics[width=0.98\textwidth]{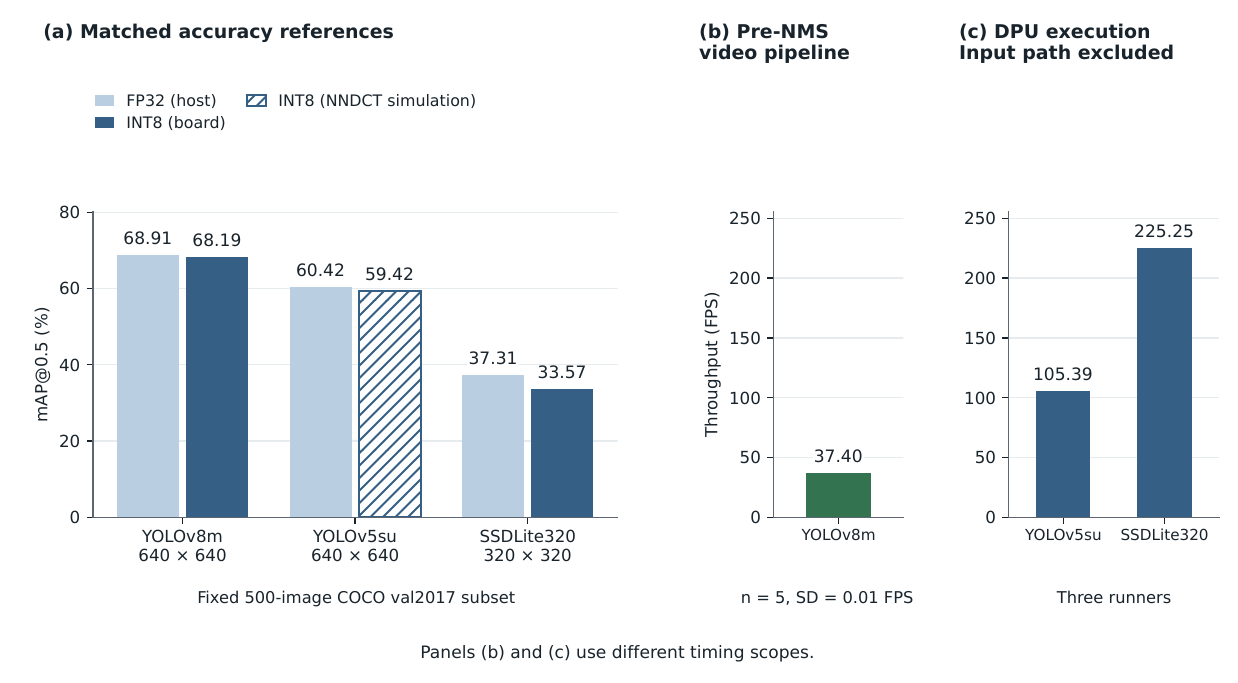}
\caption{Across three detectors from two families, INT8 accuracy stays within $0.72$ to $3.74$ mAP@0.5
points of the FP32 reference. (a) FP32 and INT8 mAP@0.5 on the same 500 COCO
\textit{val2017} images; the hatched YOLOv5su INT8 bar is an NNDCT simulation result, and the
other INT8 bars are measured on the DPU. (b) YOLOv8m pre-NMS video-pipeline throughput
($n=5$). (c) YOLOv5su and SSDLite320 DPU-execution rates, which exclude the per-frame
input path. Separate panels prevent these different timing scopes from forming one ranking.}
\label{fig:three_model}
\end{figure*}

Fig.~\ref{fig:three_model} and Table~\ref{tab:three_model_results} show that the same
procedure brings three detectors from two families to INT8 execution within $0.72$ to $3.74$ mAP@0.5
points of their FP32 references. All mAP values use the fixed 500-image COCO
\textit{val2017} subset and \texttt{pycocotools}; YOLOv8m uses letterbox preprocessing, and
SSDLite320 uses its $320\times320$ preprocessing. The YOLOv8m and SSDLite320 INT8 values are
measured on the physical DPU. For YOLOv5su, accuracy was evaluated with the NNDCT quantized model, and throughput was measured on the ZCU102 using the compiled model. The YOLOv8m rate is a pre-NMS video-pipeline rate over five repetitions.
The YOLOv5su and SSDLite320 rates are DPU execution rates with three runners over 1000
frames; their timed regions exclude per-frame video decoding and preprocessing, so they are not ranked against the YOLOv8m rate. Each $\Delta$ in the table compares INT8 with the FP32 result of the same weights, geometry, and evaluator, and each time per frame is the reciprocal of throughput rather than single-frame latency. The SSDLite320 FP32 mAP@0.5 is that of its B2 variant and its mAP@0.5:0.95 that of the stock network.

\begin{table*}[!t]
\centering
\caption{THREE MODELS, TWO DETECTOR FAMILIES: BOARD RATES WITH LABELED PHYSICAL OR SIMULATED INT8 ACCURACY (FIXED 500-IMAGE COCO \textit{VAL2017} SUBSET, OFFICIAL \texttt{pycocotools}).}
\label{tab:three_model_results}
\scriptsize
\setlength{\tabcolsep}{3.0pt}
\begin{tabular}{@{}>{\raggedright\arraybackslash}p{0.10\textwidth}>{\raggedright\arraybackslash}p{0.145\textwidth}c>{\centering\arraybackslash}p{0.10\textwidth}>{\centering\arraybackslash}p{0.15\textwidth}c>{\centering\arraybackslash}p{0.13\textwidth}>{\raggedright\arraybackslash}p{0.13\textwidth}@{}}
\toprule
\textbf{Model} & \textbf{Deployed file} & \textbf{\shortstack{DPU\\subgraphs}} & \textbf{\shortstack{FP32 mAP\\@0.5 /\\@0.5:0.95}} & \textbf{\shortstack{INT8 mAP\\@0.5 /\\@0.5:0.95}} & \textbf{\shortstack{$\Delta$\\mAP@0.5}} & \textbf{\shortstack{Throughput\\(time/frame)}} & \textbf{Timing scope} \\
\midrule
YOLOv8m, $640^2$ & LeakyReLU, faithful C2f split & 1 & $68.91$ / $51.88$ & $\mathbf{68.19}$ / $\mathbf{51.50}$ (board) & $-0.72$ & $\mathbf{37.40\pm0.01}$~FPS ($26.74$~ms), $n=5$ & pre-NMS video pipeline \\
YOLOv5su, $640^2$ & A3 LeakyReLU, fine-tuned & 1 & $60.42$ / $43.64$ & $59.42$ / $42.42$ (NNDCT simulation) & $-1.00$ & $105.39$~FPS ($9.49$~ms) & DPU execution, 3 runners \\
SSDLite320, $320^2$ & B2 cascaded static pooling & 1 & $37.31$ / $23.79$ & $\mathbf{33.57}$ / $\mathbf{21.47}$ (board) & $-3.74$ & $225.25$~FPS ($4.44$~ms) & DPU execution, 3 runners \\
\bottomrule
\end{tabular}
\par
\end{table*}

\subsection{Stepwise Throughput Ablation}
\label{sec:throughput_results}
\begin{figure*}[!t]
\centering
\includegraphics[width=\textwidth]{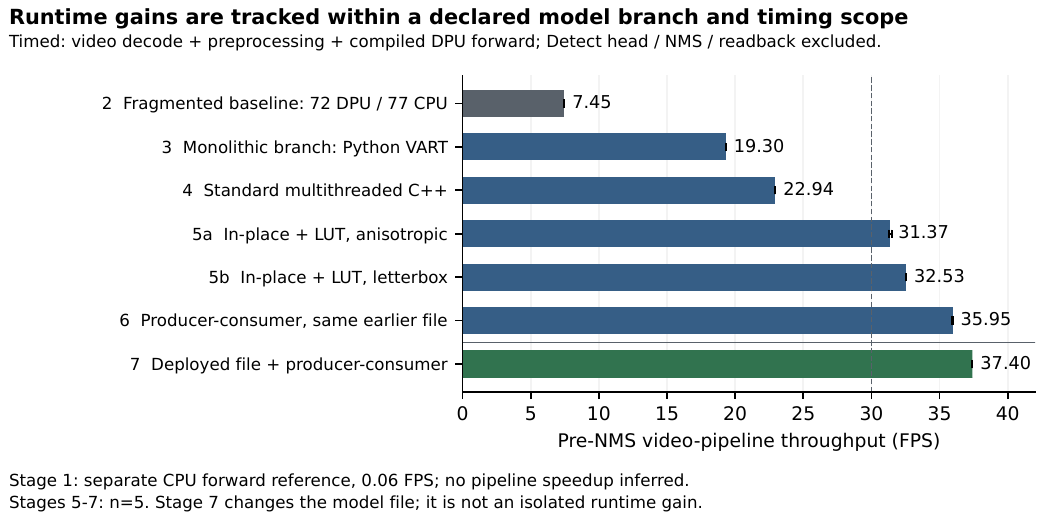}
\caption{Graph consolidation removes the first bottleneck and host-side changes remove the second:
the fragmented baseline reaches $7.45$~FPS, the earlier monolithic branch reaches
$35.95$~FPS after runtime changes, and the
deployed file reaches $37.40$~FPS in the same runtime. Stage~1 is a separate
contextual CPU reference; only stages 2--7 share the on-board timing boundary. Graph fusion
gives $2.59\times$ (stage 2$\rightarrow$3). Relative to stage~3, the zero-copy and
lookup-table runtime gives $1.63\times$ and $1.69\times$ for anisotropic and letterbox input
(stages 5a and 5b), and the producer--consumer runtime adds $1.105\times$ (stage 6). Stage~7
uses the deployed model file, whose weights and compiler workload differ, so the step from
stage~6 to stage~7 is not a runtime-only gain.}
\label{fig:throughput}
\end{figure*}

Fig.~\ref{fig:throughput} and Table~\ref{tab:throughput_ablation} trace Step~3 of the
procedure as a staged sequence in which each stage adds one change to the previous
configuration. We present this
result before the accuracy results; this order of presentation does not change the diagnostic
order of the GNR procedure. The figure contains one separate host reference and six on-board
stages. Stages 2--7 share the same timing boundary. It
includes video decoding, preprocessing, and the compiled backbone--neck DPU forward pass.
It excludes detection decoding, NMS, and output-tensor host readback.
Stage 2 is the fragmented baseline; stages 3--6 follow the earlier monolithic throughput
branch and its runtime interventions. Stage 7 switches to the deployed file under the same runtime and
boundary. Stage~1 is a bare CPU forward pass on a
synthetic input and serves only as a contextual reference. We report incremental ratios only between consecutive stages that share the on-board timing boundary, and each time per frame is elapsed wall time divided by the number of processed frames rather than single-frame latency in a concurrent pipeline. Stages 3--6 use the earlier monolithic throughput file and stage 7 the deployed file, whose compiler workload is $62.925$ instead of $63.274$~GOP and whose weights differ; the stage-6-to-stage-7 change is therefore not a runtime-only gain. The repeated common-boundary protocol, which yields $31.37\pm0.11$~FPS, supersedes an earlier single-run observation of $30.62$~FPS.

\begin{table*}[!t]
\centering
\caption{YOLOV8M THROUGHPUT ACROSS GRAPH, PREPROCESSING, AND RUNTIME CONFIGURATIONS. STAGES 2--7 SHARE THE SAME PRE-NMS TIMING BOUNDARY.}
\label{tab:throughput_ablation}
{\footnotesize
\begin{tabular}{llcccc}
\toprule
\textbf{Stage} & \textbf{Implementation} & \textbf{Graph partition} & \textbf{Time/frame} & \textbf{FPS} & \textbf{Incremental gain} \\
\midrule
1 & ARM Cortex-A53 only (FP32) & none (CPU) & 16\,666 ms & 0.06 & context only \\
2 & Unmodified graph, Vitis AI & 72 DPU / 77 CPU & 134.2 ms & 7.45 & on-board reference \\
3 & Graph surgery + Python VART & 1 DPU / 0 CPU & 51.8 ms & 19.30 & $2.59\times$ vs. 2 \\
4 & Standard multithreaded C++ & 1 DPU / 0 CPU & 43.6 ms & 22.94 & $1.19\times$ vs. 3 \\
5a & Anisotropic, zero copy + LUT ($n=5$) & 1 DPU / 0 CPU & 31.88 ms & $31.37\pm0.11$ & $1.37\times$ vs. 4 \\
5b & Letterbox, zero copy + LUT ($n=5$) & 1 DPU / 0 CPU & 30.74 ms & 32.53 & $1.42\times$ vs. 4 \\
6 & Letterbox, producer--consumer pipeline ($n=5$) & 1 DPU / 0 CPU & 27.82 ms & $35.95\pm0.01$ & $1.105\times$ vs. 5b \\
7 & \textbf{This work: deployed file, pipeline ($n=5$)} & \textbf{1 DPU / 0 CPU} & \textbf{26.74 ms} & $\mathbf{37.40\pm0.01}$ & new model file \\
\bottomrule
\end{tabular}}

\end{table*}

\begin{table}[!t]
\centering
\caption{FIVE-REPETITION WITHIN-SESSION SUMMARY OF \\THE FINAL RUNTIME.}
\label{tab:throughput_repeatability}
\resizebox{\columnwidth}{!}{%
\begin{tabular}{lccccc}
\toprule
\textbf{Geometry} & \textbf{$n$} & \textbf{Mean FPS} & \textbf{Sample SD} & \textbf{Min.--max. FPS} & \textbf{Mean time} \\
\midrule
Anisotropic & 5 & 31.37 & 0.11 & 31.21--31.50 & 31.8808 s \\
Letterbox & 5 & 32.53 & 0.00$^{\dagger}$ & 32.53--32.53 & 30.7445 s \\
Letterbox, pipeline & 5 & 35.95 & 0.01 & 35.94--35.96 & 27.8163 s \\
\textbf{Deployed file, pipeline} & \textbf{5} & \textbf{37.40} & \textbf{0.01} & \textbf{37.39--37.41} & \textbf{26.7376 s} \\
\bottomrule
\end{tabular}}
\end{table}

Three main conclusions follow. First, fusing the graph into a single partition alone
yields a $2.59\times$ gain ($7.45\rightarrow19.30$~FPS). Under this timing boundary, the
result indicates that the reference design is limited by network partitioning rather than by
arithmetic capacity. Second, once
the graph is monolithic, host-side (PS) optimization alone raises throughput by
$1.63\times$ for anisotropic input and $1.69\times$ for letterbox input. The Python-to-C++
port contributes $1.19\times$ (stage 3$\rightarrow$4). Relative to stage~4, zero-copy CMA
access, table-based normalization, and loop unrolling add $1.37\times$ for anisotropic
input and $1.42\times$ for letterbox input. These host-side data-path optimizations push
the system past the real-time threshold of 30~FPS. Third, decoupling input preparation from
DPU dispatch raises the letterbox rate of the same file by $1.105\times$
($32.53\rightarrow35.95$~FPS). With the deployed file, the same runtime sustains
$37.40\pm0.01$~FPS. Relative to the analytical
upper bound in \eqref{eq:roofline}, the effective pre-NMS pipeline-to-roofline ratios of the deployed file and of
the two earlier-file stages 5b/5a are
\begingroup
\setlength{\abovedisplayskip}{5pt}
\setlength{\belowdisplayskip}{5pt}
\begin{equation}
\begin{aligned}
\eta_{\mathrm{pipe}}^{\mathrm{deployed}} &= \frac{37.4005}{58.58}\times100\%=63.84\%,\\[7pt]
\eta_{\mathrm{pipe}}^{\mathrm{LB}} &= \frac{32.5262}{58.26}\times100\%=55.83\%,\\[7pt]
\eta_{\mathrm{pipe}}^{\mathrm{AN}} &= \frac{31.3672}{58.26}\times100\%=53.84\%.
\end{aligned}
\label{eq:efficiency}
\end{equation}
\endgroup
The numerators include host-side decoding and preprocessing, whereas the denominator is
the arithmetic ceiling of the accelerated partition. This ratio does not directly measure MAC-array occupancy or DPU hardware utilization. Normalizing by
the compiler workloads gives an effective processed-workload rate of $2353.4$~GOPS for the
deployed file ($62.925$~GOP/frame); the earlier pipelined stage reaches $61.71\%$ of its
$58.26$~FPS reference.

\subsection{Accuracy and Quantization Ablation}
\label{sec:accuracy}
Table~\ref{tab:accuracy_ablation} traces Step~2 of the procedure for YOLOv8m and states which
differences are matched. Its central finding is that a demonstrated export defect makes the earlier low board accuracy unsuitable as evidence of a PTQ limit. Rows (1)--(2) use the unmodified Ultralytics forward pass with letterbox preprocessing, whereas rows (3)--(7) run the exported backbone--neck followed on the host by the floating-point detection head of the same checkpoint. All rows share the 500 image IDs, the NMS thresholds (confidence $0.001$, IoU $0.65$, at most $300$ detections), and \texttt{pycocotools}. Row (5) is an earlier export of the LeakyReLU checkpoint whose split \texttt{C2f} branches carried Hardswish activations and a BatchNorm $\varepsilon$ different from the trained value; rows (6)--(7) use a separately fine-tuned Hardswish file and serve only the geometry comparison. The $\dagger$-marked $\Delta$ is the matched physical-deployment gap between desktop FP32 and silicon INT8 under identical weights, geometry, and postprocessing, so it combines quantization, compiler mapping, and physical execution. The deployed operating point is reached in three
steps:
\begin{enumerate}
\setlength{\itemsep}{0pt}
\item \textbf{Activation substitution with FP32 retraining.} After the activation and
\texttt{C2f} transformations in Section~\ref{sec:partition}, the network is retrained in FP32.
Under the same plain-letterbox evaluator, stock YOLOv8m scores $71.45\%$ and the retrained
LeakyReLU checkpoint $68.91\%$ mAP@0.5.
\item \textbf{Faithful export.} The static C2f split with copied activation and BatchNorm
parameters reproduces the checkpoint exactly in FP32: the maximum absolute difference of the
P3/P4/P5 outputs is $0$, and the exported graph scores the same $68.91\%$/$51.88\%$.
\item \textbf{Calibration-only PTQ and physical execution.} With the same weights, letterbox
geometry, NMS thresholds, image IDs, and evaluator, the compiled file reaches $68.19\%$
mAP@0.5 and $51.50\%$ mAP@0.5:0.95 on the ZCU102 DPU.
\end{enumerate}

\begin{table*}[!t]
\centering
\caption{STEP 2: YOLOV8M ACCURACY ABLATION ON COCO \textit{VAL2017} (500-IMAGE SUBSET, OFFICIAL \texttt{pycocotools}). \\EXPORT EQUIVALENCE IS CHECKED BEFORE THE DEPLOYMENT GAP IS INTERPRETED.}
\label{tab:accuracy_ablation}
{\footnotesize
\setlength{\tabcolsep}{4pt}
\begin{tabular}{@{}>{\raggedright\arraybackslash}p{0.31\textwidth}llcc>{\raggedright\arraybackslash}p{0.24\textwidth}@{}}
\toprule
\textbf{Configuration} & \textbf{Execution} & \textbf{\shortstack{Number\\format}} & \textbf{mAP@0.5} & \textbf{mAP@0.5:0.95} & \textbf{$\Delta$ mAP@0.5 (reference)} \\
\midrule
(1) Stock YOLOv8m, SiLU & Host & FP32 & 71.45\% & 54.67\% & --- (reference) \\
(2) LeakyReLU($26/256$), 48-epoch retraining & Host & FP32 & 68.91\% & 51.88\% & $-2.54$ vs.\ (1), observed \\
(3) Faithful export of (2), static C2f & Host & FP32 & 68.91\% & 51.88\% & $0.00$ vs.\ (2); max.\ output $|\Delta|=0$ \\
\textbf{(4) Deployed file, PTQ, letterbox (this work)} & \textbf{ZCU102 DPU} & \textbf{INT8} & \textbf{68.19\%} & \textbf{51.50\%} & $\mathbf{-0.72}$ vs.\ (3)\,$^{\dagger}$ \\
\midrule
\multicolumn{6}{@{}l}{\textit{Export and geometry ablations with earlier files}} \\
(5) Unfaithful export: 16 Hardswish, altered BatchNorm & ZCU102 DPU & INT8 & 31.53\% & 21.65\% & $-36.66$ vs.\ (4), earlier export path \\
(6) Hardswish file, letterbox & ZCU102 DPU & INT8 & 64.62\% & 47.43\% & $-0.08$ vs.\ its host FP32 ($64.70\%$) \\
(7) Hardswish file, anisotropic & ZCU102 DPU & INT8 & 61.74\% & 45.32\% & $-2.88$ vs.\ (6), geometry \\
\bottomrule
\end{tabular}}

\end{table*}

\subsubsection{Export Fidelity Before Quantization}
Rows (4) and (5) are both compiled into one DPU subgraph and evaluated with the same board
protocol, yet they differ by $36.66$ mAP@0.5 points. The difference arises in the exported
graph: the unfaithful split replaced the activation of the 16 C2f input branches and altered
their BatchNorm parameters, so the network no longer computed the trained function before
any integer arithmetic was applied. Their calibration runs are not documented as identical,
so the full difference does not isolate export from calibration or compilation. The export
check nevertheless demonstrates a pre-quantization defect; the earlier low result cannot
by itself establish a limit of calibration-only PTQ.
Because FP32 equivalence of the faithful export was verified first, the remaining
$0.72$-point difference can be assigned to deployment.

\subsubsection{Matched Physical-INT8 Deployment Gap}
We measure the deployment gap directly on hardware. Holding fixed the weights, letterbox
geometry, confidence and NMS thresholds, \texttt{pycocotools} invocation, and the 500-image
evaluation set, physical INT8 execution of the deployed file yields $68.19\%$ mAP@0.5 and
$51.50\%$ mAP@0.5:0.95, against $68.91\%$ and $51.88\%$ in desktop FP32. The matched gaps are
$0.72$ and $0.38$ points; the INT8 network retains $98.96\%$ of its FP32 mAP@0.5. These
differences bound the aggregate effect of quantization, compiler mapping, and physical
accelerator execution; without a bit-accurate software INT8 comparison, we do not interpret
them as pure quantization effects.

We form the fixed subset by sorting the COCO \textit{val2017} files by ascending image ID
and taking the first 500 IDs. The SHA-256 digest of the image-ID list is
\texttt{449b1de44028a0ce6b7156dfe81178c7}\allowbreak%
\texttt{45d034000bed63f74706cdefa256b003}.
This rule is reproducible, but it is neither random nor class-stratified sampling.

\begin{table}[!t]
\centering
\caption{MATCHED DESKTOP FP32 VERSUS PHYSICAL INT8 EXECUTION OF THE DEPLOYED YOLOV8M FILE: THE DEPLOYMENT GAP IS CONCENTRATED IN SMALL OBJECTS.}
\label{tab:size_breakdown}
\begin{tabular}{lccc}
\toprule
\textbf{Metric} & \textbf{Desktop FP32} & \textbf{DPU INT8} & \textbf{$\Delta$} \\
\midrule
mAP@0.5              & 68.91 & \textbf{68.19} & $-0.72$ \\
mAP@0.75             & 56.29 & 56.73 & $+0.44$ \\
mAP@0.5:0.95         & 51.88 & \textbf{51.50} & $-0.38$ \\
\midrule
mAP small ($<32^2$)  & 33.99 & 30.66 & $-3.33$ \\
mAP medium           & 58.14 & 57.24 & $-0.90$ \\
mAP large ($>96^2$)  & 64.24 & 63.87 & $-0.37$ \\
\midrule
AR@100               & 66.66 & 66.34 & $-0.32$ \\
\bottomrule
\end{tabular}

\end{table}

\subsubsection{Breakdown by Metric and Object Size}
Table~\ref{tab:size_breakdown} breaks down the matched deployment gap of the deployed file.
The gap is concentrated in small objects ($-3.33$ points), whereas medium and large objects
lose $0.90$ and $0.37$ points and mAP@0.75 changes by $+0.44$ points. The loss is therefore concentrated in the
small-object class, and mAP@0.75 does not decrease. We did not analyse image contrast,
occlusion, or other scene attributes, so we do not attribute the small-object loss to a
specific cause, and the mAP@0.75 result alone does not establish that localization behaviour
is preserved in general. The size pattern differs from that of the earlier Hardswish file,
whose gap widened with the IoU threshold. The geometry contrast is measured with the earlier Hardswish file, for which
both preprocessing paths were run on the board. Switching from letterbox to anisotropic
preprocessing lowers its mAP@0.5 from $64.62\%$ to $61.74\%$, a matched $2.88$-point
difference that directly isolates the geometry change. By contrast, the $2.96$-point
($64.70-61.74$) difference between desktop FP32 letterbox execution and physical INT8
anisotropic execution of that file changes two conditions at once and is not a pure geometry effect. Both columns of Table~\ref{tab:size_breakdown} use the same checkpoint, the FP32 column being the plain-letterbox evaluation of row (2) in Table~\ref{tab:accuracy_ablation}, which the faithful export reproduces exactly; AR@100 is the average recall with at most $100$ detections per image.

\subsubsection{Pairing Accuracy with Throughput}
Using the same compiled file and the same letterbox geometry, the accuracy evaluation
yielded $68.19\%$ mAP@0.5 and the separate pre-NMS video benchmark sustained
$37.40\pm0.01$~FPS over five runs (Table~\ref{tab:operating_points};
repetitions in Table~\ref{tab:throughput_repeatability}). Both numbers therefore describe one
\texttt{xmodel} rather than two separately optimized binaries. The earlier rows align separate files by
geometry only. In both earlier branches, letterbox is favorable (throughput $+3.70\%$, mAP@0.5 $+2.88$ points); we report this as a parallel trend, not as a causal within-file effect. In Table~\ref{tab:operating_points}, rows marked $^{a}$ use the earlier Hardswish file and rows marked $^{b}$ the earlier LeakyReLU throughput file with five timing windows per geometry in one board session; all rates follow the same 1000-frame pre-NMS protocol and all mAP values the same 500-image subset. Each row of Table~\ref{tab:throughput_repeatability} uses five distinct 1000-frame timing windows within one board and program session rather than separate sessions, and the deployed-file coefficient of variation is $0.02\%$. Its $\dagger$-marked $0.00$ denotes the observed sample dispersion at the four-decimal precision of the wall-time recording; it does not rule out finer-scale physical variability. \begin{table}[!t]
\centering
\caption{THROUGHPUT AND ACCURACY OPERATING POINTS.}
\label{tab:operating_points}
\resizebox{\columnwidth}{!}{%
\begin{tabular}{lcccc}
\toprule
\textbf{Configuration} & \textbf{Geometry} & \textbf{mAP@0.5} & \textbf{FPS} & \textbf{Same file} \\
\midrule
\textbf{Deployed LeakyReLU file} & \textbf{Letterbox} & \textbf{68.19\%} & $\mathbf{37.40\pm0.01}$ & \textbf{yes} \\
Earlier files & Letterbox & 64.62\%$^{a}$ & 32.53$^{b}$ & no \\
Earlier files & Anisotropic & 61.74\%$^{a}$ & $31.37\pm0.11^{b}$ & no \\
\bottomrule
\end{tabular}}
\end{table}
\subsection{Subpixel Localization Accuracy}
Table~\ref{tab:subpixel} compares physical INT8 and desktop FP32 coordinates with identical weights on the earlier Hardswish file; this analysis was not repeated for the deployed file. It measures displacement from FP32, not ground truth. Class-wise matching uses confidence $>0.5$ and IoU $0.7$, yielding 1940 pairs over 500 images.

\begin{table}[!t]
\centering
\caption{COORDINATE DISPLACEMENT BETWEEN MATCHED DESKTOP FP32 AND PHYSICAL DPU
INT8 OUTPUTS (EARLIER HARDSWISH FILE).}
\label{tab:subpixel}
\setlength{\tabcolsep}{4pt}
\begin{tabular}{lcccc}
\toprule
\textbf{Quantity (px)} & \textbf{Median} & \textbf{Mean} & \textbf{p95} & \textbf{\shortstack{Systematic\\bias}} \\
\midrule
$|\Delta x|$      & \textbf{0.28} & 0.75 & 2.54 & $-0.03$ \\
$|\Delta y|$      & \textbf{0.30} & 0.78 & 2.41 & $-0.20$ \\
$|\Delta w|$      & 0.49 & 1.47 & 4.69 & $+0.16$ \\
$|\Delta h|$      & 0.55 & 1.55 & 5.21 & $+0.53$ \\
\midrule
Radial displacement & \textbf{0.56} & --- & 4.37 & --- \\
\bottomrule
\end{tabular}

\end{table}
Median center displacement is subpixel ($0.28$~px in $x$, $0.30$~px in $y$, $0.56$~px radial); $72.7\%$ of pairs lie within one pixel. With \eqref{eq:inverse}, this supports localization preservation under letterbox, not a hard error bound. The heavy-tailed distribution has means about $2.6\times$ the medians and exceptional errors of tens of pixels. Box-dimension displacement approaches twice the center displacement, with $+0.53$~px height bias. The matched deployment gap also widens from $0.08$ to $0.76$ points under the stricter mAP metric. This is consistent with perturbing the DFL distribution but does not isolate rounding as the cause. The anisotropic C++ path lacks the tested exact inverse mapping and is excluded from this claim.

\subsection{Comparison with Edge-AI Platforms}
\label{sec:sota}
Table~\ref{tab:sota_comparison} contextualizes reported throughput; only its final row is measured here.

\begin{table*}[!t]
\centering
\caption{SELECTED REPORTED DETECTOR THROUGHPUT RESULTS IN PUBLISHED EDGE DEPLOYMENTS.}
\label{tab:sota_comparison}
\footnotesize
\setlength{\tabcolsep}{4pt}
\resizebox{\textwidth}{!}{%
\begin{tabular}{@{}lllll@{}}
\toprule
\textbf{Platform} & \textbf{\shortstack{Detector\\(workload)}} & \textbf{Reported rate} & \textbf{Scope} & \textbf{Source} \\
\midrule
Raspberry Pi 5, CPU only & YOLOv8l ($43.63$~M par.) & $0.27$~FPS & pipeline, incl. decoding$+$NMS & \cite{suchy2026review} \\
Raspberry Pi 5 $+$ Hailo-8 NPU & YOLOv8l ($43.63$~M par.) & $8.17$~FPS & pipeline, incl. decoding$+$NMS & \cite{suchy2026review} \\
Jetson Orin NX, TensorRT INT8 & YOLOv8l ($43.63$~M par.) & $15.94$~FPS & pipeline, incl. decoding$+$NMS & \cite{suchy2026review} \\
ZedBoard XC7Z020, Fixed-16 & YOLOv2 ($29.47$~GOP) & $1.02$~FPS ($30$~GOPS) & accelerator & \cite{zhai2023fpgabased} \\
XCZU9EG $+$ Vitis AI DPU, INT8 & YOLOv3-ADAS-pruned-0.9 ($5.5$~GOP) & $84.1$~FPS ($463$~GOPS) & accelerator & \cite{zhai2023fpgabased} \\
\textbf{This work, ZCU102, INT8} & \textbf{YOLOv8m} ($62.925$~GOP) & $\mathbf{37.40}$~\textbf{FPS} ($26.7$~ms/frame; $2353$~GOPS) & \textbf{pipeline, pre-NMS} & measured here ($n=5$) \\
\bottomrule
\end{tabular}}

\end{table*}
The source protocols differ in detector, data set, resolution, number format, and timing scope. The first three rows use YOLOv8l ($43.63$~M parameters versus $25.9$~M here) and include decoding and NMS. The two external FPGA rows are accelerator-only measurements of YOLOv2/YOLOv3 derivatives. Our pre-NMS pipeline includes video decoding and preprocessing but excludes output readback, detection decoding, and NMS. No external row is a model- and scope-matched control; no cross-row speedup or latency-determinism advantage is inferred.

Accuracy is omitted because the sources mix mAP@0.5 and mAP@0.5:0.95 across different data sets; the FPGA rows use non-COCO traffic data. Comparing these with our 500-image subset would impose an unsupported ranking. A controlled comparison requires remeasurement under one protocol.

The closest hardware context is the XCZU9EG Vitis AI baseline in \cite{zhai2023fpgabased}: $84.1$~FPS for a pruned $5.5$-GOP YOLOv3 gives $463$~GOPS. Likewise, our $2353$~GOPS multiplies throughput by the compiled $62.925$-GOP backbone--neck workload, excluding the head. These calculated arithmetic rates describe distinct operating regimes; neither establishes methodological superiority. Every non-ZCU102 row reproduces a value reported under its source's own protocol and was not remeasured here; the two FPGA rows are the comparison values tabulated in \cite{zhai2023fpgabased}. The ZCU102 $26.7$~ms/frame is the reciprocal of throughput over the 1000-frame stream, not a measured single-frame latency.

\subsection{Traceable Mapping of the GNR Procedure to the Case Study}
\label{sec:gnr_traceability}
Table~\ref{tab:gnr_traceability} maps each GNR step defined for convolutional detectors in
Section~\ref{sec:method} to the corresponding decision in the YOLOv8m--ZCU102 case study.
It also lists the measurements that support each decision. The table introduces no new
experimental results. Instead, it summarizes which general diagnostic question each existing
ablation answers. In this way, it separates the transferable measurement and decision rules
from the interventions specific to this case.

\begin{table*}[!t]
\centering
\caption{TRACEABLE MAPPING OF THE THREE GNR DOMAINS AND FINAL VALIDATION TO THE YOLOV8M CASE STUDY.}
\label{tab:gnr_traceability}
\scriptsize
\setlength{\tabcolsep}{3.5pt}
\renewcommand{\arraystretch}{1.02}
\begin{tabular}{@{}
>{\raggedright\arraybackslash}p{0.105\textwidth}
>{\raggedright\arraybackslash}p{0.175\textwidth}
>{\raggedright\arraybackslash}p{0.19\textwidth}
>{\raggedright\arraybackslash}p{0.235\textwidth}
>{\raggedright\arraybackslash}p{0.225\textwidth}@{}}
\toprule
\textbf{GNR stage} & \textbf{Measured symptom} & \textbf{General decision rule} &
\textbf{YOLOv8m--ZCU102 implementation} & \textbf{Experimental evidence} \\
\midrule
Graph compatibility & Subgraph, CPU-fallback, and partition-boundary counts &
Identify the unsupported or dynamic operation; replace it with a hardware-compatible
equivalent within the accuracy budget, then recompile. &
SiLU $\rightarrow$ $\mathrm{LeakyReLU}(26/256)$; dynamic \textit{chunk}
$\rightarrow$ two static $1\times1$ convolutions. &
$149\rightarrow1$ subgraph; CPU fallback $77\rightarrow0$;
$7.45\rightarrow19.30$~FPS. \\

Numerical fidelity & Export equivalence and matched mAP differences under the same data and metric &
Verify the exported function first; then compare conditions one at a time and state the
causal limits of the remaining differences. &
FP32 export check; calibration-only PTQ of the deployed file; letterbox--anisotropic
comparison in the earlier Hardswish file. &
Retrained LeakyReLU $-2.54$ (observed); export max.\ $|\Delta|=0$; matched physical INT8
$-0.72$; unfaithful export $31.53\%$; geometry $-2.88$ points. \\

Runtime & Decoding, preprocessing, copy, and accelerator-feeding costs &
Reprofile after graph consolidation; intervene only in the newly measured bottleneck. &
Zero-copy CMA access, a 256-entry LUT, three workers mapped to three DPU cores, and a
producer--consumer pipeline. &
$19.30\rightarrow32.53\rightarrow35.95$~FPS (earlier file, letterbox); scope-matched
host-runtime gain $1.86\times$ (stage 3$\rightarrow$6). \\

Causal validation & Analytical ceiling, timing scope, and model-file identity &
Report gain against the analytical limit and report speed and accuracy jointly only for
the same binary. &
$58.58$~FPS ideal arithmetic ceiling of the deployed file; five timing repetitions under the
same 1000-frame pre-NMS boundary. &
$37.40\pm0.01$~FPS and $68.19\%$ mAP@0.5 from the same file; $63.84\%$ pipeline-to-roofline
ratio. \\
\bottomrule
\end{tabular}
\end{table*}

\subsection{GNR Decisions Across Three Detector Architectures}
\label{sec:cross_model}
We compare the compiler partitions, accuracy changes, and board measurements for YOLOv5su and SSDLite320 with the YOLOv8m case study.

\subsubsection{Graph Gate}
\begin{figure*}[!t]
\centering
\includegraphics[width=0.9\textwidth]{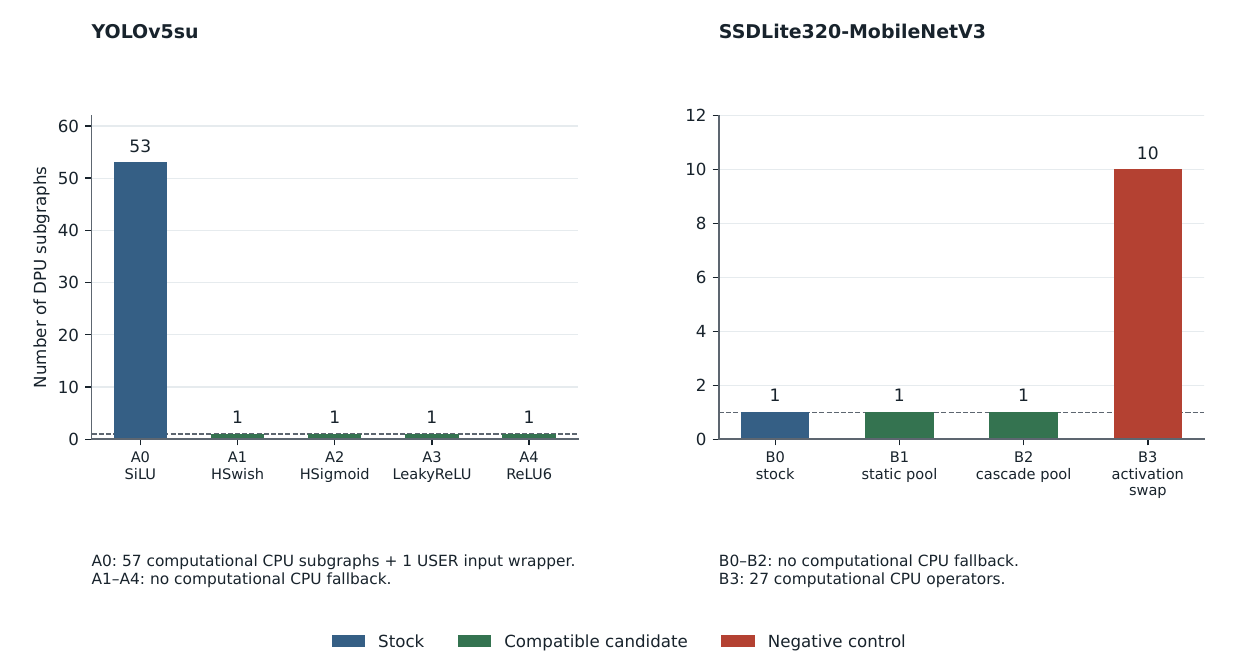}
\caption{The graph gate transfers across detector families but selects different actions. In
compiled \texttt{xmodel} files, the stock SiLU graph of YOLOv5su forms 53 DPU subgraphs
and 58 non-DPU partitions, of which 57 carry computation and one is a USER input wrapper,
counted as in Table~\ref{tab:cross_model_graph}; each A1--A4 activation candidate forms one
DPU subgraph. Stock SSDLite320 (B0) is already
monolithic; B1 and B2 preserve this state, whereas the B3 negative control, which transfers
the YOLO activation substitution, fragments the graph into 10 DPU subgraphs. No single
operator substitution is claimed to be universal.}
\label{fig:cross_model_graph}
\end{figure*}

Fig.~\ref{fig:overview} (bottom) follows the same GNR gates on two additional detectors with the ZCU102/Vitis AI target unchanged. YOLOv5su uses C3 rather than C2f and has no dynamic \textit{chunk} \cite{ultralytics_yolov5u}; SSDLite320 uses a $320\times320$ MobileNetV3 backbone and a different output format \cite{howard2019mobilenetv3,liu2016ssd}. Before compilation, reconnecting the original heads verifies the tensor cuts: YOLOv5su boxes and scores differ by zero over 20 images, and SSDLite's 12 raw heads reconstruct \texttt{bbox}/class outputs with zero maximum difference. Table~\ref{tab:cross_model_graph} and Fig.~\ref{fig:cross_model_graph} then diagnose compiler--operator interaction.

For SSDLite's eight SE blocks, we test increasingly invasive rewrites of global \texttt{AdaptiveAvgPool2d(1)} followed by broadcast multiplication. B1 uses fixed kernels $k\in\{40,20,10\}$. B2 cascades kernels bounded by 8 ($40=8\cdot5$, $20=5\cdot4$, $10=5\cdot2$); equal group sizes make the mean of means mathematically exact. B3 also substitutes LeakyReLU for Hardswish, testing transfer of the YOLO intervention. B4 removes SE, breaks FP32 equivalence, and is reserved as a last resort. Stock, B1, and B2 already compile monolithically, so B4 is unnecessary. B2 is retained for its equivalent FP32 function and static, bounded pooling, not because stock SSDLite fails the graph gate.

\begin{table*}[!t]
\centering
\caption{STEP 1 ACROSS DETECTOR FAMILIES: TRANSFER OF THE GRAPH DIAGNOSIS TO YOLOV5SU AND SSDLITE320. INPUT/OUTPUT WRAPPERS ARE NOT COUNTED AS COMPUTATIONAL CPU FALLBACK.}
\label{tab:cross_model_graph}
\scriptsize
\setlength{\tabcolsep}{3.2pt}
\renewcommand{\arraystretch}{1.04}
\begin{tabular}{@{}
>{\raggedright\arraybackslash}p{0.12\textwidth}
>{\raggedright\arraybackslash}p{0.14\textwidth}
>{\centering\arraybackslash}p{0.08\textwidth}
>{\raggedright\arraybackslash}p{0.23\textwidth}
>{\raggedright\arraybackslash}p{0.36\textwidth}@{}}
\toprule
\textbf{Model} & \textbf{Compiled candidate} & \textbf{DPU subgraphs} &
\textbf{Non-DPU computation} & \textbf{GNR decision} \\
\midrule
YOLOv5su & A0, stock SiLU & 53 & SiLU and conversion operations in 57 CPU subgraphs,
plus one USER input wrapper & Graph gate fails: fragmentation is directly associated
with the SiLU path. \\
YOLOv5su & A1--A4: Hardswish, Hardsigmoid, LeakyReLU, ReLU6 & 1 & None; only one
input and one output wrapper & The graph gate passes for all four candidates; the
numerical-fidelity gate must determine which candidate is usable. \\
SSDLite320 & B0, stock & 1 & None; 12 \texttt{fix2float} outputs and the input node are
I/O boundaries only & The graph is already monolithic: no intervention is required for
graph compatibility. \\
SSDLite320 & B1/B2, static and cascaded SE pooling & 1 & None & Both rewrites keep one
subgraph; B2 is exact (FP32 differs from stock by only $0.00035$ mAP@0.5 points over 500
COCO images) and is the deployed SSDLite model file. \\
SSDLite320 & B3, activation substitution & 10 & 9 depthwise convolutions and 18
constant operations fall back to the CPU & Negative control: blindly transferring a
YOLO-like substitution worsens SSDLite partitioning. \\
\bottomrule
\end{tabular}
\end{table*}

The contrasting outcomes are important to the transfer test. YOLOv5su needs an activation intervention to remove fragmentation, whereas SSDLite starts with a monolithic graph and does not need that repair. Applying the YOLO-style substitution to SSDLite instead produces the B3 negative control. GNR transfers the diagnostic question and acceptance criterion; the compiler report, not the case-study recipe, determines whether a particular rewrite should be retained.

\subsubsection{Numerical Gate}
Graph compatibility alone is insufficient: on the fixed 500-image subset, stock YOLOv5su reaches $62.811\%$ mAP@0.5, but unadapted A3 LeakyReLU gives $0.263\%$ FP32 and $0.490\%$ desktop PTQ. The numerical gate therefore triggers retraining. After 30 epochs on an RTX A6000, full-split validation records $55.97\%$ mAP@0.5, $39.75\%$ mAP@0.5:0.95, $65.02\%$ precision, and $51.70\%$ recall.

On the fixed subset, official \texttt{pycocotools} gives $60.4236\%/43.6401\%$ FP32. PTQ with 100 calibration images disjoint from evaluation gives $59.4206\%/42.4200\%$ through NNDCT \texttt{torch\_quantizer("test")}; the matched gaps are $1.0030/1.2202$ points (Table~\ref{tab:yolov5su_finetuned_accuracy}). These are bit-aware software-simulation results; bit-level hardware identity is unverified. The fine-tuned backbone--neck compiles to one \texttt{DPUCZDX8G\_ISA1\_B4096} subgraph in \texttt{yolov5su\_A3\_leakyrelu\_finetuned.xmodel}. Its measured speed is $105.39$~FPS (Section~\ref{sec:cross_onboard}), but its physical INT8 accuracy remains unmeasured.

\begin{table}[!t]
\centering
\caption{YOLOV5SU A3 ADAPTATION AND PTQ-SIMULATION RESULTS. THE FULL SPLIT AND FIXED
$500$-IMAGE SUBSET ARE REPORTED SEPARATELY.}
\label{tab:yolov5su_finetuned_accuracy}
\scriptsize
\setlength{\tabcolsep}{3.0pt}
\begin{tabular}{@{}
>{\raggedright\arraybackslash}p{0.34\columnwidth}
>{\raggedright\arraybackslash}p{0.22\columnwidth}
>{\centering\arraybackslash}p{0.15\columnwidth}
>{\centering\arraybackslash}p{0.18\columnwidth}@{}}
\toprule
\textbf{Configuration} & \textbf{Scope} & \textbf{mAP@0.5} & \textbf{mAP@0.5:0.95} \\
\midrule
A3, adapted FP32 & full \textit{val2017} & $55.97$ & $39.75$ \\
A3, adapted FP32 & fixed $500$ & $60.42$ & $43.64$ \\
A3, NNDCT PTQ INT8 simulation & same fixed $500$ & $59.42$ & $42.42$ \\
\midrule
Matched FP32$-$PTQ gap & same fixed $500$ & $1.00$ & $1.22$ \\
\bottomrule
\end{tabular}
\end{table}

SSDLite B2 preserves FP32 mAP@0.5 ($37.3129\%\rightarrow37.3126\%$, 500 images). Calibration-only PTQ yields physical $33.57\%$ mAP@0.5 and $21.47\%$ mAP@0.5:0.95. The first
is $3.74$ points below the B2 FP32 mAP@0.5 reference; the second is $2.32$ points below the
stock-network FP32 mAP@0.5:0.95 reference, since no B2-specific mAP@0.5:0.95 measurement was
made (Table~\ref{tab:three_model_results}). No retraining or per-channel calibration was applied to reduce them. Thus, the numerical gate records different outcomes: adaptation and matched simulation for YOLOv5su, versus an equivalent FP32 rewrite and physical INT8 evaluation for SSDLite.

For YOLOv5su, the full-split training validation and the fixed-subset evaluation are deliberately kept separate: their absolute scores are not interchangeable. The PTQ gap uses only the paired subset measurements and therefore does not subtract a full-split FP32 score from a subset INT8 score. For SSDLite, the near-zero FP32 rewrite difference and the larger physical-INT8 difference likewise describe different transitions, rather than one undifferentiated accuracy loss.

\subsubsection{Decisions Across the Three Models}
Table~\ref{tab:three_model_decisions} compares decisions rather than raw model quality.
Because the models differ in input size, detector capacity, and timing boundary, their FPS
and mAP values do not form a head-to-head leaderboard.

\begin{table*}[!t]
\centering
\caption{ONE GNR DECISION CHAIN, THREE MODEL-SPECIFIC OUTCOMES. VALUES WITH DIFFERENT
TIMING OR NUMERICAL BOUNDARIES ARE LABELED RATHER THAN RANKED.}
\label{tab:three_model_decisions}
\scriptsize
\setlength{\tabcolsep}{3.2pt}
\renewcommand{\arraystretch}{1.05}
\begin{tabular}{@{}
>{\raggedright\arraybackslash}p{0.105\textwidth}
>{\raggedright\arraybackslash}p{0.205\textwidth}
>{\raggedright\arraybackslash}p{0.255\textwidth}
>{\raggedright\arraybackslash}p{0.205\textwidth}
>{\raggedright\arraybackslash}p{0.17\textwidth}@{}}
\toprule
\textbf{Model} & \textbf{Graph gate and decision} & \textbf{Numerical gate and decision} &
\textbf{Runtime evidence} & \textbf{Evidence boundary} \\
\midrule
YOLOv8m & $149\rightarrow1$; replace SiLU and dynamic \textit{chunk}. & Faithful export verified
in FP32; calibration-only PTQ passes; physical INT8 $68.19\%$ mAP@0.5 ($-0.72$). & Same file:
$37.40\pm0.01$~FPS, letterbox, $n=5$. & Pre-NMS video pipeline: decode, preprocess, and DPU
backbone--neck. \\
YOLOv5su & $53\rightarrow1$; compatible activation screening removes fragmentation. &
Zero-shot $0.263\%$ fails; 30-epoch adaptation reaches $55.97\%$ FP32 on the full
split. On the same fixed $500$ images, FP32/PTQ simulation is $60.42\%/59.42\%$;
the fine-tuned model file compiles to one DPU subgraph. & Fine-tuned file: $105.39$~FPS,
three runners. & $59.42\%$ is NNDCT simulation; physical accuracy is not measured. Per-frame
decoding, preprocessing, readback, head decoding, and NMS are not included. \\
SSDLite320 & Stock, B1, and B2 graphs are $1$; the exact B2 pooling rewrite is retained. B3 negative control gives 10. &
Stock/B2 FP32: $37.3129\%/37.3126\%$ mAP@0.5; B2 physical INT8 $33.57\%$. &
$225.25$~FPS, three runners. & Same DPU-execution boundary as YOLOv5su. \\
\bottomrule
\end{tabular}
\end{table*}

\subsubsection{On-Board Execution of the Additional Models}
\label{sec:cross_onboard}
With three runners and 1000 inputs, the fine-tuned YOLOv5su and SSDLite B2 files reach $105.39$ and $225.25$~FPS. Their $9.49$ and $4.44$~ms/frame are reciprocal throughput, not single-frame latency. These DPU-execution measurements exclude per-frame decoding, preprocessing, readback, detection decoding, and NMS; they are not scope-matched to YOLOv8m's video pipeline. Only single mean rates are recorded, without YOLOv8m's five-repeat dispersion.

\begin{table}[!t]
\centering
\caption{EARLIER SINGLE-RUN SYNTHETIC DPU MICROBENCHMARKS ($1000$ FRAMES, $n=1$).}
\label{tab:cross_model_microbench}
\scriptsize
\setlength{\tabcolsep}{3.2pt}
\begin{tabular}{@{}lccc@{}}
\toprule
\textbf{Model / graph} & \textbf{1 worker} & \textbf{3 workers} & \textbf{Scaling} \\
\midrule
SSDLite B0, stock & 120.82~FPS & --- & --- \\
SSDLite B2, monolithic control & 121.95~FPS & 225.31~FPS & $1.85\times$ \\
YOLOv5su A3, prior monolithic model file & 52.53~FPS & 102.56~FPS & $1.95\times$ \\
\bottomrule
\end{tabular}
\end{table}

Table~\ref{tab:cross_model_microbench} retains earlier single-run worker-scaling controls; its YOLOv5su A3 file has different weights. The stock YOLOv5su $34.29$~FPS harness is excluded: it invokes 53 DPU subgraphs with independent buffers without reconstructing CPU operators or inter-partition data flow. It cannot establish functional stock throughput or a speedup against $52.53$~FPS. Likewise, $8/4$~FPS ``CPU baselines'' generated by \texttt{sleep} and preprocessing-only LUT rates are excluded because they do not measure inference.

\section{DISCUSSION, LIMITATIONS, AND FUTURE WORK}
\label{sec:discussion}

The three detectors required different interventions on the same board. We use those differences to examine which parts of the procedure transfer and how the measurement scope limits comparisons with other platforms.

\subsection{Transferability and Claim Boundary}
The GNR procedure transfers at the level of diagnostic questions and measurements. Its graph stage applies when a compiler splits the graph at unsupported or dynamic operations. Its numerical
stage applies when architectural conversion, low-precision execution, and preprocessing
can introduce distinct errors. Its runtime stage applies when a host processor feeds
an accelerator through an explicit memory path. These conditions occur in many vendor
DPU and edge neural-processing-unit (NPU) flows, even though the offending operators and the best replacements can
differ by model and toolchain.

Accordingly, this paper does not claim that LeakyReLU, static $1\times1$ convolutions,
FP32 adaptation, PTQ calibration, or zero-copy buffering will provide the same gains for every vision model. It claims
that graph compatibility should be established before numerical fidelity is attributed,
and that the host path should be reprofiled after accelerator-side bottlenecks are
removed. Section~\ref{sec:cross_model} applies the same decision chain to YOLOv5su and
SSDLite320. The controls are complementary. YOLOv5su shows fragmentation removal,
rejection at the numerical gate, and recovery through the prescribed retraining branch.
SSDLite shows that, when the stock graph is already monolithic, the procedure accepts only
exact rewrites (B2) and rejects a transferred substitution that fragments the graph (B3)
before proceeding to runtime characterization. Hence, the pipeline
is applied to all three models, but its decisions and terminal evidence differ.
For YOLOv8m, all three layers are validated with one compiled file: one DPU subgraph, a
$0.72$-point physical deployment gap, and $37.40\pm0.01$~FPS in the pre-NMS pipeline. For
SSDLite320, graph equivalence and physical INT8 accuracy are measured on the board. For
YOLOv5su, retraining, NNDCT PTQ simulation, monolithic compilation, and a board execution
rate are available; its physical INT8 accuracy remains open.

\subsection{Limitations}
The following seven limitations define the scope of the claims in this work:
\begin{itemize}
\item \textbf{Scope of cross-model validation:} The YOLOv5su INT8 accuracy is an NNDCT
simulation, not a board result. The YOLOv5su and SSDLite320 board rates are DPU execution
rates without the per-frame input path and without five-run dispersion, so they do not match
the scope of the YOLOv8m pre-NMS video pipeline.

\item \textbf{Scope of the COCO-subset validation:} Accuracy is evaluated on a
fixed 500-image subset of COCO \textit{val2017} with the official
\texttt{pycocotools} implementation. Every configuration in
Table~\ref{tab:accuracy_ablation} uses the same images and tools, so the reported accuracies
are measured within this experimental scope. They are not the official score on all 5000
\textit{val2017} images. A full-split evaluation would improve external comparability and
reduce sampling uncertainty; it would not invalidate the present 500-image validation.
The 200 calibration images overlap this subset. Calibration uses no labels, but a
held-out claim would require disjoint calibration and evaluation images.

\item \textbf{Training-protocol confounding in the architecture-associated gap:} The
unmodified stock baseline and the graph-compatible model, which was retrained for 48 epochs,
are not documented as sharing identical training histories. The observed $2.54$-point
mAP@0.5 gap therefore holds only under the training protocol used here. Isolating the
architecture-only component requires retraining both networks with matched initialization,
schedule, augmentation, data order, and seed.

\item \textbf{Statistical nature of spatial validation:} The localization displacement
in Table~\ref{tab:subpixel} is computed over $1940$ matched detections of the earlier
Hardswish file and was not repeated for the deployed file. Because the error distribution is heavy-tailed, ``subpixel'' accuracy describes a general tendency, not a hard upper bound.

\item \textbf{Geometry evidence from earlier files:} The letterbox--anisotropic accuracy
comparison uses the earlier Hardswish file, and the corresponding throughput comparison uses
the earlier throughput file; the deployed file was measured only with letterbox. All
repetitions were executed within one board/program session, the run sequence did not strictly
alternate, and core temperature was not logged. Thermal drift therefore cannot be excluded,
and we do not interpret the observed spreads as purely random measurement noise.

\item \textbf{Scope of the throughput measurement:} The timed region includes video
decoding, preprocessing, and the compiled backbone--neck DPU forward pass. It excludes
detection decoding, NMS, and host readback of the three INT8 output tensors. Therefore,
$37.40$~FPS is the throughput of the pre-NMS forward-path pipeline, not of a complete
application or of the DPU core alone. Application-level throughput requires a
complete-pipeline measurement that includes output readback, detection decoding, and NMS.

\item \textbf{Benchmark-stream content:} The throughput test loops a $768\times432$
overhead video of a parking lot. This low-motion sequence contains no scene transition
and generally fewer than three vehicles per frame (mean absolute interframe luminance
difference $2.66$). With the input fixed at $640\times640$, scene density does not change the DPU
arithmetic within the reported pre-NMS scope. A complete pipeline that includes decoding and
NMS can, however, scale with the number of candidates above threshold, so a dense second
stream is needed to characterize its tail latency.
\end{itemize}

\subsection{Scaling Headroom}
With a pipeline-to-roofline ratio of $63.84\%$ in Section~\ref{sec:throughput_results}, the
deployed pre-NMS pipeline lies $36.16$ percentage points below the ideal arithmetic ceiling.
This difference does not directly measure idle DPU capacity, because the numerator includes
host work. Two mechanisms may nevertheless reduce it. Offloading H.264/H.265 decoding from the
PS to a separate, compatible hardware decoder could recover CPU cycles. The XCZU9EG
does not contain the hardened Video Codec Unit available in the EV device family
\cite{xilinx_ug1085}; that route requires additional hardware or a different target,
not merely a change of GStreamer element. The host-side breakdown has not been profiled, so neither the
current decoding share nor the recoverable fraction is quantified. Independently, structured
channel pruning of the C2f stages with Vitis AI Optimizer (\texttt{vai\_p\_pytorch}) would
reduce $C_{\mathrm{frame}}$. Reducing it from $62.925$ to $50.0$~GOP would raise the ideal
arithmetic bound $F_{\max}=P_{\mathrm{peak}}/C_{\mathrm{frame}}$ of \eqref{eq:roofline} to
$73.73$~FPS. If the present pipeline-to-roofline ratio were preserved against that bound,
the pipeline would reach approximately $47.07$~FPS. This value is a conditional projection,
not a measurement; host costs and changed compiler mapping could invalidate the
constant-ratio assumption.

\subsection{Position Relative to Reported Results}
Recent literature provides context rather than a matched quantitative comparator.
\cite{luo2026quantizationaware} studies QAT when PTQ is insufficient for INT8
detectors on FPGA targets; that result does not establish that our FP32 training
used QAT. \cite{tasci2025fpgaqnn} discusses memory and compute benefits of
quantized FPGA inference. An off-device YOLOv8l TensorRT example reports a
$2.1$-point mAP@0.5:0.95 difference \cite{suchy2026review}, but its model,
toolchain, and metric scope differ from this case study. Our matched physical gap is
$0.38$ mAP@0.5:0.95 points, but because model, toolchain, and execution differ, we do not
rank the two values. The model-scale trend identified by design-space surveys
\cite{hozhabr2025survey,mittal2024comprehensive} also appears in the throughput
literature. Systematic benchmarks report that large detectors remain below
real-time rates on CPU- and GPU-class embedded platforms \cite{suchy2026review}.
Single-board-computer studies likewise expose deployment tradeoffs from YOLOv8 through
YOLOv12 \cite{shalash2026benchmarking}. The present partitioning strategy is designed
specifically to escape this regime. Third, we find that achieved speed is limited more by
host-side data movement than by accelerator arithmetic. This finding agrees with edge-platform
benchmarks, in which throughput saturates well below nominal compute capacity as the
system workload and software stack change \cite{aljami2026benchmarking}. None of these
sources conflicts with the measurements reported here. Collectively, they show that the
gap to the analytical upper bound is a general property of deployed pipelines rather
than a peculiarity of this implementation.

\section{CONCLUSION}
\label{sec:conclusion}
This work formulated the GNR co-design procedure for deploying vision
models on fixed-instruction-set edge accelerators. We validated it through a full-scale
YOLOv8m case study on a three-core \texttt{DPUCZDX8G B4096} DPU on the Xilinx ZCU102 and
applied it to two further detectors. The procedure first establishes graph compatibility.
It then verifies that the exported graph computes the trained function and evaluates
numerical changes through staged comparisons with explicit control levels. Finally, it
rebalances the host runtime once accelerator-side bottlenecks have been removed. In the case
study, this order reveals graph fragmentation, an export defect that would otherwise be
mistaken for a quantization collapse, and a host-side input bottleneck.

For YOLOv8m, replacing SiLU with $\mathrm{LeakyReLU}(26/256)$ and making the C2f tensor
splits static collapses 149 partitions into one DPU subgraph with zero CPU fallback. A faithful export, exact in FP32, and calibration-only PTQ give a single
compiled file whose physical INT8 accuracy is $68.19\%$ mAP@0.5 ($51.50\%$ mAP@0.5:0.95) on a
fixed 500-image COCO \textit{val2017} subset, $0.72$ points below its matched FP32 reference
of $68.91\%$. The same file sustains $37.40\pm0.01$~FPS ($26.74$~ms per frame, $n=5$) in a
pre-NMS on-board video pipeline, or $63.84\%$ of its ideal arithmetic reference. An earlier
export of the same checkpoint that carried 16 Hardswish activations and altered BatchNorm
parameters reached only $31.53\%$ on the same board, which shows that the earlier low result
cannot be interpreted as a quantization-only limit. Graph consolidation increased throughput from $7.45$ to $19.30$~FPS ($2.59\times$). Subsequent host-runtime changes raised it from $19.30$ to $35.95$~FPS with letterbox input (a further $1.86\times$).

Applying the procedure to two additional models makes the boundary of generalization
concrete. Stock YOLOv5su is split into 53 DPU subgraphs, whereas four compatible activation
candidates each compile to one subgraph. The unadapted A3 LeakyReLU variant scores
$0.263\%$ mAP@0.5 in FP32 on the fixed subset, which fails the numerical gate and triggers the
retraining branch; after adaptation, NNDCT PTQ simulation
reaches $59.42\%$ against a $60.42\%$ FP32 reference, and the fine-tuned file runs at
$105.39$~FPS on the board. Stock SSDLite320 is already a single subgraph. Its exact cascaded
static pooling rewrite (B2) keeps one subgraph, reaches $33.57\%$ physical INT8 mAP@0.5
against $37.31\%$ in FP32, and runs at $225.25$~FPS, whereas transferring the YOLO LeakyReLU
substitution (B3) fragments the graph into 10 DPU subgraphs. All three models exercise the
same GNR logic yet lead to different, measurement-driven decisions; the transferable
contribution is the diagnostic and gate sequence, not a single architectural rewrite.

The case study supports three broader, conditional lessons. First, on a fixed-instruction-set accelerator,
operator-level substitution should be guided by measured partitioner constraints rather
than applied as a generic model rewrite. Second, INT8 accuracy loss should be attributed to
quantization only after export equivalence has been verified; here, the earlier export path and the corrected deployment differ by
$36.66$ points, whereas the faithful export has a matched aggregate deployment gap of $0.72$ points.
Third, accelerator-only optimization is insufficient when the host cannot sustain the
required input rate; once graph and numerical issues are resolved, the
host-side input path became the binding constraint in this case study. With letterbox
preprocessing, overlapping input preparation with DPU execution increased the pre-NMS rate
from $32.53$ to $35.95$~FPS on the same compiled file, and the deployed file sustained
$37.40$~FPS with the same runtime. These findings do not assert identical gains
for all vision models. Instead, they demonstrate how the GNR procedure can locate the
stage responsible for an observed loss and test, through staged measurements, the model- and
platform-specific actions required to reach an efficient deployment. The next measurement extends the timed region to output
readback, detection decoding, and NMS.

\balance
\bibliographystyle{IEEEtran}
\bibliography{references}

\end{document}